\documentclass[11pt,a4paper]{article}
\usepackage{jheppub}

\usepackage[T1]{fontenc}
\usepackage{lmodern}
\usepackage{xcolor}
\usepackage{mathtools}
\usepackage{multirow}
\usepackage{comment}
\usepackage{booktabs,array}
\usepackage{tikz}
\usetikzlibrary{arrows.meta,decorations.markings}

\newcommand{\dd}{\mathrm{d}}
\newcommand{\cL}{\mathcal{L}}

\newcommand{\bimp}{b_{\mathrm{imp}}}

\allowdisplaybreaks[1]
\hypersetup{
  hidelinks,
  pdftitle={Time Delays, Causality and Self-Duality in Nonlinear Electrodynamics},
  pdfauthor={Sera Cremonini and Mohammad Moezzi}
}

\title{Time Delays, Causality and Self-Duality in Nonlinear Electrodynamics}

\author{Sera Cremonini}
\author{and Mohammad Moezzi}

\affiliation{Department of Physics, Lehigh University,\\
Bethlehem, PA 18015, USA}

\emailAdd{cremonini@lehigh.edu}
\emailAdd{mom323@lehigh.edu}

\abstract{
To explore how classical scattering observables constrain effective field
theories (EFTs), we study the propagation of light in the field of a charged
source in four-dimensional nonlinear electrodynamics, for Lagrangians that depend
algebraically on the field strength. Working at fixed charge in the geometric
optics approximation, we compute the time delay, deflection angle and radial
transit delay for each polarization, and identify sufficient conditions for all
three to be non-negative. We apply our results to a parity-invariant bottom-up
EFT through eight-derivative order, and ask to what extent causality and
electric-magnetic self-duality constrain its Wilson coefficients. We compare with
Born-Infeld theory, where they are fixed by the UV completion. We show that
discrete self-duality suffices to determine the first subleading corrections to
the time delays from the leading ones. Continuous self-duality further fixes the
signs of both six-derivative couplings, independently of causality, and leads to
an exact cancellation between the nonlinear correction to the electric field of
the source and the next-order optical response, leaving only the contribution
from the probe trajectory. Finally, we show that a simple combination of
the time delay and deflection angle gives access to the six-derivative
couplings of a generic EFT, while in continuously self-dual theories the
helicity-flip probability is sensitive to the first possible departure from
Born-Infeld theory, at eight-derivative order.
}

\begin{document}
\maketitle 

\section{Introduction}

An effective field theory (EFT) includes all interactions allowed by the
low-energy symmetries, but the requirement of a consistent ultraviolet (UV)
completion can impose nontrivial restrictions on their coefficients.
Understanding these restrictions is one of the driving motivations behind 
the $S$-matrix bootstrap (see~\cite{Kruczenski:2022lot} for a review)
and, for theories coupled to gravity, the
swampland program (for a review see e.g. \cite{Palti:2019pca}).
Another approach to constraining higher-derivative
interactions is to require that a probe propagates causally in a
nontrivial classical background~\cite{Adams:2006}.
A particularly interesting application
of this idea to gravity is the seminal work of CEMZ~\cite{Camanho:2014apa}, who used time delays
in high-energy scattering to constrain higher-derivative corrections
to the graviton three-point coupling. This approach has since been
explored in a variety of gravitational settings, including black hole
backgrounds~\cite{Papallo:2015TimeDelay,deRham:2021GravityEFT}
and charged shockwaves~\cite{Cremonini:2023,Cremonini:2024lxn,Grojean:2025}.

Theories of nonlinear electrodynamics provide a
particularly simple setting in which to explore this question. 
In Maxwell theory, a photon passing a static charge in flat space
follows a straight null ray, regardless of the strength of the
electric field. Once nonlinear interactions are included, however,
the field can both delay the photon and bend its trajectory, with
different effects for the two polarizations.
For weak fields, and assuming parity invariance, 
such interactions can be described 
through an EFT expansion in powers of the field strength,
\begin{equation}
 \mathcal L=-\frac14F^2
 +\frac{1}{\kappa^2}\Bigl[b_2(F^2)^2+b_3(F\widetilde F)^2\Bigr]
 +\frac{1}{\kappa^4}\Bigl[b_4(F^2)^3+b_5F^2(F\widetilde F)^2\Bigr]
 +\mathcal O(F^8)\, ,
 \label{eq:intro-eft}
\end{equation}
where $F^2=F_{\mu\nu}F^{\mu\nu}$, $F\widetilde F=F_{\mu\nu}\widetilde F^{\mu\nu}$
with $\widetilde F$ the dual field strength, and $\kappa$ sets the scale of the
nonlinear interactions.
Our aim is to understand what these scattering observables can tell us about the
couplings $b_i$, and what further restrictions follow from electric-magnetic
self-duality.
Unless otherwise specified, by self-duality we mean invariance of the source-free equations of motion and the Bianchi identity under \emph{continuous} electric-magnetic duality rotations.

In our earlier work on charged
shockwaves~\cite{Cremonini:2023,Cremonini:2024lxn} we found that,
in the absence of gravity, requiring a non-negative time delay for
each photon polarization reproduces the familiar positivity bounds $b_2,b_3\geq0$
on the four-photon interactions \cite{Adams:2006}. This led us to
ask whether the same argument could constrain the six- and
higher-derivative interactions. The difficulty is that causality
constrains the \emph{total} time delay. A negative correction can
reduce a positive leading delay without giving rise to a time
advance. While its sign alone gives no independent bound on the
six-derivative couplings, we can still ask whether their contribution
can be isolated in an observable for which the leading term vanishes.

In the usual shockwave limit there is a further obstacle. To keep
the laboratory time delay finite as the Lorentz factor $\gamma$
of the source tends to infinity, one typically scales the charge $q$ of the source to zero
with $\gamma q^2$ held fixed (see e.g. the discussion in \cite{Cremonini:2023,Cremonini:2024lxn}). A term proportional to $q^{2n}$ in
the rest frame of the source then scales as $\gamma^{1-n}$ in the
laboratory delay. 
As a result, 
only the four-photon contribution survives in this scaling limit, and 
the very terms we would like to probe thus
disappear. 
To circumvent this problem, here we solve the scattering problem
at fixed charge and finite boost, for which all orders acquire the
same boost factor (note that in \cite{Cremonini:2024lxn} we had already stressed the need to go beyond the scaling limit when studying shockwaves).

Even at fixed charge, causality alone does not fix the signs of the subleading
couplings. We therefore also look for arguments unrelated to causality that
might offer a ``UV window'' into their structure.
For guidance we have turned to Born-Infeld theory. 
For slowly varying
fields, the Born-Infeld action describes the nonlinear interactions
of the abelian gauge field on a $D3$-brane in string
theory~\cite{Tseytlin:1999BI}. 
Once we fix the strength of the four-photon interaction, the
coefficients of all higher powers of the field strength in this
action are determined.
Thus, it provides us with  a concrete example of
how a UV completion correlates the coefficients of an infinite
number of interactions in the low-energy theory.
Moreover, Born-Infeld electrodynamics in four dimensions
is self-dual~\cite{Gibbons:1995cv}. By imposing this symmetry
on the bottom-up theory we can ask how much of the Born-Infeld expansion follows from self-duality
alone, and at what order photon scattering can first distinguish
Born-Infeld theory from other self-dual theories.

In this paper, we consider
parity-invariant Lagrangians
$\mathcal L(S,P)$ admitting a Maxwell weak-field limit, where
$S=-F_{\mu\nu}F^{\mu\nu}/4$ and
$P=-F_{\mu\nu}\widetilde F^{\mu\nu}/4$. 
We work in flat space and allow for arbitrary powers of $F$, while neglecting
derivatives acting on it.
In the geometric optics approximation, we compute the scattering phase acquired by each of the two photon polarizations as it propagates through the electric field of a static, spherically symmetric source.
From the scattering phase, we then derive general expressions
for the time delay $\Delta t_i$ at fixed incident impact parameter $\bimp$,
the deflection angle $\Theta_i$, and the radial transit delay $\tau_i$, where
$i=1,2$ labels the two photon polarizations.
We apply these results first to a bottom-up EFT expansion,
retaining terms through eight-derivative order (i.e. $\sim F^8$), and
then to Born-Infeld theory, where we can study the propagation
of the probe beyond the weak-field regime.

Non-linear theories of electrodynamics (NLED) described by $\mathcal L(S,P)$  have a long history  (for reviews see e.g.~\cite{Plebanski:1970zz,Aschieri:2008ns,Sorokin:2021tge},
and for recent developments on causality and duality invariance see~\cite{Schellstede:2016,Bandos:2020jsw,Russo:2023,Russo:2024llm,Russo:2024xnh}).
The optical geometry of Born-Infeld theory and the bending of light
by a static charge have been studied in detail
(see e.g.~\cite{Kim:BIdeflection,BeltranJimenez:2024BI}). Our interest
here is in how the nonlinear interactions enter the time delay -- and related scattering observables -- and what they tell us about the structure of a bottom-up EFT.
In particular, once we know the leading delay, how much additional
information is needed to predict the first correction?
We find that in analytic self-dual theories the answer is none. More generally,
suitable combinations of observables isolate interactions that are hidden in
the individual time delays.
We now summarize our main results, leaving a detailed discussion to
Section~\ref{sec:result-discussions}.

In a generic theory of nonlinear electrodynamics, the leading
time delay is determined by the four-derivative interactions. 
The first subleading correction has three
distinct origins. The first is the next-order optical response to the Coulomb
field of the source, which involves both the six-derivative couplings and terms
quadratic in the four-derivative ones. The second is the nonlinear correction to
the electric field of the source, and the third is the trajectory of the probe,
which is no longer a straight line. Interestingly, we find that in any analytic
self-dual theory the first two contributions cancel \emph{exactly}. The entire
first subleading correction is then determined by the trajectory of the probe,
including its deflection and the shift in its point of closest approach, both
induced by the four-derivative interactions alone.

Thus, for both polarizations, knowledge of the leading
time delay suffices to predict the first subleading
correction. This relation is universal within the class
of analytic self-dual theories. 
At large impact parameter, in the rest frame of the source, we find that the time delays of both
polarizations are given by the same expression through the
first subleading order,
\begin{equation}
 \Delta t_i=\frac{a}{\bimp^3}+\frac{175}{36\pi}\,\frac{a^2}{\bimp^7}
 +\mathcal O(\bimp^{-11})\,,
\end{equation}
where the single constant $a$ is set by the four-derivative coupling $b_2=b_3$
and the charge $q$ of the source.
Once we match the leading delay to that of Born-Infeld
theory, agreement at the next order follows automatically.

The same symmetry also answers our earlier question about the signs of the
six-derivative couplings. In terms of the expansion~\eqref{eq:intro-eft}, it
requires $b_3=b_2$ and $b_4=b_5=-8b_2^2$, so that both $b_4$ and $b_5$ are
non-positive, irrespective of the sign of $b_2$. Even if we relax the requirement
of continuous electric-magnetic duality to a discrete
symmetry~\cite{Gibbons:1995cv}, $b_4$ remains non-positive, while the sign of
$b_5$ is no longer fixed. In this case, the cancellation described above persists
for the photon polarization in the scattering plane, while it can fail for the
other. Nevertheless, the leading time delays of the two polarizations still
determine the first subleading corrections to both.

It is natural to ask whether this cancellation extends
beyond the first subleading correction. Within the class of analytic self-dual theories for which
the four-derivative couplings are positive, we show that
requiring the cancellation to persist to all orders in
the optical functions is equivalent to requiring the
absence of birefringence (i.e., both polarizations propagating identically) on purely electric backgrounds.
Either condition selects Born-Infeld theory.

Any other theory in this class is therefore birefringent, and a circularly
polarized photon provides a particularly simple way of detecting this effect.
When the two
linear components overlap coherently with equal amplitudes, the
probability of a change in helicity depends only on their relative
phase~\cite{Dinu:2013gaa} (see also~\cite{Macleod:2023asi}).
As we will see, the latter is sensitive to the difference $\Delta t_1-\Delta t_2$ between the time delays we have computed in this paper. 
In a weak-field EFT expansion, the order at which the two delays first differ depends on the
relations among the Wilson coefficients.
In Born-Infeld theory the delays are equal, and the probability vanishes at
leading order in geometric optics. In any other analytic self-dual theory they
still agree through six-derivative order, so the first possible signal comes
directly from the departure of the eight-derivative coupling from its
Born-Infeld value. An interaction that is only a third-order effect in each
delay can thus become the leading effect in the helicity flip.

We can also isolate subleading interactions without assuming
self-duality. Since $\Theta_i=-d\Delta t_i/d\bimp$, 
the leading delay drops out of the combination $\bimp\Theta_i-3\Delta t_i$,
leaving the first subleading correction as the dominant term. 
Once the four-derivative
couplings are known from the leading delays, we can subtract their
contributions to this term and determine the two six-derivative couplings
separately.

Finally, for rays that turn outside the source and escape to infinity,
we show that local causality  
(i.e., the requirement that the probe doesn't exceed the
vacuum speed of light at any point along its trajectory)  guarantees a
non-negative time delay at fixed impact parameter, even for large
deflections. We identify a stronger sufficient condition on the optical
geometry which guarantees inward bending (i.e. the probe is deflected, or ``focused'', towards the source) and a non-negative radial transit delay.
Born-Infeld theory satisfies this condition 
for all scattering trajectories. 

The paper is organized as follows. 
In Section~\ref{sec:setup} we derive the optical metrics
governing the propagation of the two photon polarizations
and discuss the boosted background and the ultrarelativistic
limit. In Section~\ref{sec:time-delay} we derive general
expressions for the time delay, the deflection angle and
the radial transit delay from the scattering phase.
We then evaluate these quantities in the bottom-up EFT
and in Born-Infeld theory.
Section~\ref{SelfDualitySection} examines the constraints
that self-duality imposes on the EFT coefficients. Section~\ref{sec:result-discussions}  discusses what the scattering
observables and the helicity-flip probability can tell us about these
interactions.
We conclude with future directions in Section~\ref{sec:conclusions}.

\section{Setup}
\label{sec:setup}

We are interested in studying the propagation of a weak electromagnetic probe in the background of an electric field generated by a charged source, in theories of NLED. For simplicity, we will work mostly in the rest frame of the source, and boost to the lab frame only in the final stages of our computations.
Our analysis will take into account the effects of the nonlinear corrections to the source field on the probe, but ignore both the recoil of the source and the backreaction of the probe on the background field. 

\subsection{Theories and background}
\label{sec:setup-background}

We consider nonlinear electrodynamics in four dimensions, with an action depending on the field strength but not on its derivatives\footnote{Theories with an arbitrary
Lagrangian $\mathcal L(S,P)$ form the Pleba\'nski
class~\cite{Schellstede:2016}.},
\begin{equation}
 \mathcal I=\int d^4x\sqrt{-\eta}\,\mathcal L(S,P),\qquad
 S=-\frac14F_{\mu\nu}F^{\mu\nu},\qquad
 P=-\frac14F_{\mu\nu}\widetilde F^{\mu\nu}\, ,
 \label{eq:setup-action}
\end{equation}
where\footnote{
We work in Minkowski spacetime with mostly plus signature, set $c=\hbar=1$ and use $\varepsilon^{txyz}=+1$ in Cartesian
coordinates.} $F=dA$ and the dual field strength is $\widetilde F^{\mu\nu}=\tfrac12\varepsilon^{\mu\nu\alpha\beta}
F_{\alpha\beta}$. We assume parity invariance,
$\mathcal L(S,P)=\mathcal L(S,-P)$, set
$\mathcal{L}(0,0)=0$ and 
require the theory to reduce to the canonical Maxwell term in the weak-field limit\footnote{More precisely, we require $\mathcal{L}=\mathcal{L}_S (0,0) S+\mathcal{O}((S,P)^2)$, with $\mathcal{L}_S (0,0) >0$.}, $\mathcal{L}=S+\mathcal{O}((S,P)^2)$.
A constant $\theta P$ term is topological and is omitted.

We are interested in studying two models in particular.
First, we work with a generic, parity-invariant \emph{bottom-up} (BU) theory $\mathcal L_{\mathrm{BU}}$, 
in which the action is expanded perturbatively in powers of $S/\kappa^2$ and 
$P^2/\kappa^4$, 
\begin{equation}
 \begin{aligned}
 \mathcal L_{\mathrm{BU}}={}&\beta_1 S
 +\frac{1}{\kappa^2}\bigl(\beta_2 S^2+\beta_3 P^2\bigr)\\[2pt]
 &+\frac{1}{\kappa^4}\bigl(\beta_4 S^3+\beta_6 SP^2\bigr)\\[2pt]
 &+\frac{1}{\kappa^6}\bigl(\beta_8 S^4+\beta_{10} S^2P^2+\beta_{12} P^4\bigr)
 +O(\kappa^{-8}),
 \end{aligned}
 \label{eq:setup-bottom-up}
\end{equation}
where $\kappa$ is the field-strength scale suppressing the nonlinear
operators and has dimensions of mass squared ($S$ and $P$ have mass dimension four).
The Wilson coefficients $\beta_i$ in the effective field theory
(EFT) expansion~\eqref{eq:setup-bottom-up} are dimensionless. 
We keep $\beta_1=\mathcal L_S(0,0)>0$ arbitrary, with
$\beta_1=1$ in canonical Maxwell normalization.

The second model we examine is the well-known \emph{Born-Infeld} (BI) theory $\mathcal L_{\mathrm{BI}}$, whose action is described by the fully non-linear Lagrangian
\begin{equation}
 \mathcal L_{\mathrm{BI}}
 =b^2\left(1-\sqrt{1-\frac{2S}{b^2}-\frac{P^2}{b^4}}\right),
 \qquad b>0 \, ,
 \label{eq:setup-born-infeld}
\end{equation}
where the coupling $b$ also has dimensions
of mass squared. The Born-Infeld weak-field
expansion requires $|S|/b^2\ll1$ and $P^2/b^4\ll1$,
and gives
\begin{equation}
\label{BIexpansion}
   \mathcal L_{\mathrm{BI}}
    =S+\frac{S^2+P^2}{2b^2}
      +\frac{S^3+SP^2}{2b^4}
      +\frac{5S^4+6S^2P^2+P^4}{8b^6}
      +O(b^{-8}).
\end{equation}
Thus, Maxwell theory is recovered as $b\to\infty$ at fixed field
strength. We require the square root in~\eqref{eq:setup-born-infeld}
to be real and nonzero and choose the branch connected to this limit.

Outside the source, the gauge field equations of motion associated with the general theory 
~\eqref{eq:setup-action} and the Bianchi
identity are given by 
\begin{equation}
 \nabla_\mu\bigl(\mathcal L_SF^{\mu\nu}
                  +\mathcal L_P\widetilde F^{\mu\nu}\bigr)=0,
 \qquad \nabla_\mu\widetilde F^{\mu\nu}=0 \, ,
 \label{eq:setup-field-equations}
\end{equation}
where subscripts on $\cL$ denote derivatives with respect to the invariants $S$ and $P$. In what follows a bar denotes a background field or a Lagrangian derivative evaluated on the background.

We consider a static, spherically symmetric electric field sourced by an external charge. In its rest frame, we use coordinates $(t,x,y,z)$, with the source sitting at the origin. We choose the $x$-axis so that 
the incident probe travels towards decreasing $x$.
We use $r$ to label the distance from the source, while
$\rho$ is the distance to the longitudinal axis,
\begin{equation}
 r^2=x^2+y^2+z^2,\qquad \rho^2=y^2+z^2,\qquad
 y=\rho\cos\phi,\quad z=\rho\sin\phi.
 \label{eq:setup-coordinates}
\end{equation}
The gauge potential and field strength -- which solve the fully non-linear equations of motion 
\eqref{eq:setup-field-equations} --
are taken to be of the form 
\begin{equation}
 \bar A=A_{t}(r)\,\dd t,\qquad
 E(r)=\bar F_{rt}=\frac{\dd A_{t}}{\dd r},\qquad
 \bar F=E(r)\,\dd r\wedge\dd t.
 \label{eq:electricSign}
\end{equation}
The corresponding background invariants are then $\bar P=0$ and $\bar S=E^2/2$. 
With the dimensionless charge parameter $q$ defined by the asymptotic Coulomb field, $E(r)\sim q/r^2$,
Gauss' law integrates to
\begin{equation}
 r^2 E(r) \, \cL_S(E^2/2,0)=\mathcal L_S(0,0) \, q \, ,
 \label{eq:setup-background}
\end{equation}
and, once the Lagrangian $\mathcal{L}(S,P) $ is fully specified,  
can be solved for $E(r)$.
The latter then, combined with the boundary condition $A_t(\infty)=0$, fixes the 
gauge field through
$A_t(r)=-\int_r^\infty E(s)\,ds$.

Far from the source, where the background field vanishes, the incident
probe approaches a straight null ray traveling towards decreasing $x$. 
Using spherical symmetry we can keep the ray on the $z=0$ plane (which we refer to as the scattering plane) and place its impact parameter along the $+y$ axis.
Choosing the origin of time fixes the incoming asymptote as
\begin{equation}
 x+t\longrightarrow0,\qquad y\longrightarrow\bimp>0
 \quad(t\to-\infty).
 \label{eq:setup-incident-ray}
\end{equation}
The impact parameter $\bimp$ is the perpendicular distance between
this incoming straight line and the source. It is fixed by the incident
data, whereas the transverse coordinate $\rho=|y|$ generally changes
as the ray bends.
On the scattering plane we introduce polar coordinates
$x=r\cos\theta$ and $y=r\sin\theta$. The angle $\theta$ is measured
from the positive $x$-axis toward the $y$-axis, 
and followed along the trajectory,
including any winding.
Note that it differs from the azimuthal angle $\phi$ about the
$x$ axis used in~\eqref{eq:setup-coordinates}. This geometry is illustrated
in figure~\ref{fig:ray-geometry}.

\subsection{Photon propagation and optical metrics}
\label{sec:setup-optics}

Next, we expand the flux in fluctuations about the background,
$F_{\mu\nu}=\bar F_{\mu\nu}+f_{\mu\nu}$, with
$f_{\mu\nu}=\nabla_\mu a_\nu-\nabla_\nu a_\mu$. 
Substituting into the gauge field equation of motion~\eqref{eq:setup-field-equations} the variations of the
two invariants,
\begin{equation}
 \delta S=-\frac12\bar F^{\alpha\beta}f_{\alpha\beta},\qquad
 \delta P=-\frac12\widetilde{\bar F}^{\alpha\beta}f_{\alpha\beta}\, ,
 \label{eq:setup-invariant-variations}
\end{equation}
we obtain the linearized probe equation,
\begin{equation}
 \begin{aligned}
 \nabla_\mu\Bigl[&
  \bar{\mathcal L}_S f^{\mu\nu}
  +\bar{\mathcal L}_P\widetilde f^{\mu\nu}
 -\frac12\bar F^{\mu\nu}
     \bigl(\bar{\mathcal L}_{SS}\bar F^{\alpha\beta}
          +\bar{\mathcal L}_{SP}\widetilde{\bar F}^{\alpha\beta}\bigr)
       f_{\alpha\beta}\\[2pt]
 &-\frac12\widetilde{\bar F}^{\mu\nu}
     \bigl(\bar{\mathcal L}_{SP}\bar F^{\alpha\beta}
          +\bar{\mathcal L}_{PP}\widetilde{\bar F}^{\alpha\beta}\bigr)
       f_{\alpha\beta}\Bigr]=0\, ,
 \end{aligned}
 \label{eq:setup-linearized-probe}
\end{equation}
where all Lagrangian derivatives are being evaluated on the background $(\bar S,\bar P)$.

We use the index $i=1,2$ to label the two physical polarizations of the fluctuations
$a_\mu^{(i)}$, which we describe in terms of a rapidly varying phase $\varphi_i$ and
a slowly varying amplitude $\mathcal A_i$ and polarization vector $\epsilon_{(i)\mu}$, so that
\begin{equation}
 \begin{gathered}
 a_\mu^{(i)}=\operatorname{Re}\!\left[
       \mathcal A_i \, \epsilon_{(i)\mu} \, e^{i\varphi_i}\right],\qquad
 k_\mu^{(i)}=\partial_\mu\varphi_i,\\[2pt]
 \varphi_{\mathrm{in}}=-\Omega \, (t+x),\qquad \Omega>0 \, ,
 \end{gathered}
 \label{eq:setup-eikonal}
\end{equation}
where $k_\mu^{(i)}$ denotes the wave covector associated with the 
(dimensionless) phases.
The function $\varphi_{\mathrm{in}}$ denotes the phase of the incoming
plane wave, before it interacts with the background. 
In the incoming region, 
both polarizations are characterized by 
$\varphi_{\mathrm{in}}$, and propagate towards decreasing $x$ with frequency $\Omega$ (in the source rest frame). 
The background then changes their
phases during propagation, leading to the time delay we are interested in computing.

We assume that the amplitude, polarization, background and wave covector
vary on a local scale $\ell_{\mathrm{bg}}$ much longer than the scale controlling the oscillations of the probe. 
In the source frame this separation of scales is measured by the ratio $\eta\sim(\Omega\ell_{\rm bg})^{-1}\ll1$, which controls the WKB 
expansion in short
wavelength~\cite{Perlick:2000,Perlick:2018}. Indeed, differentiating the oscillating exponential gives a factor of order $\Omega$, whereas differentiating a slowly varying quantity gives a factor of order $1/\ell_{\rm bg}$. Such terms are therefore suppressed by powers of $\eta$. 

At leading WKB order, each derivative acting on the oscillating
exponential supplies a factor of $ik_\mu$. In particular, for each fluctuation we have
$\partial_\alpha\partial_\beta a_\mu\simeq
-k_\alpha k_\beta\mathcal A\epsilon_\mu e^{i\varphi}$, so the leading contribution to the  
probe equation of motion~\eqref{eq:setup-linearized-probe} is quadratic in $k_\mu$. 
Thus, working to leading order in the WKB approximation determines the phases $\varphi$ and
the trajectories of the associated rays, while the next order terms (which we are ignoring) govern the amplitude and polarization
transport. 
Note that this is precisely the geometric optics, or eikonal, approximation and does not
require the deflection angle to be small.

Suppressing the mode label, the complex probe
field strength is therefore
\begin{equation}
 f_{\mu\nu}\simeq
 i\mathcal A\bigl(k_\mu\epsilon_\nu-k_\nu\epsilon_\mu\bigr)e^{i\varphi}.
 \label{eq:setup-leading-probe-field}
\end{equation}
The nonlinear terms in~\eqref{eq:setup-linearized-probe} contain contractions of this
field strength with $\bar F$ or its dual. It is convenient to 
define the following contractions with the wave vector, 
\begin{equation}
 \begin{gathered}
 V_{(1)}^\mu\equiv\widetilde{\bar F}^{\mu\nu}k_\nu,\qquad
 V_{(2)}^\mu\equiv\bar F^{\mu\nu}k_\nu,\\[2pt]
 k\cdot V_{(1)}=k\cdot V_{(2)}=0 \, ,
 \end{gathered}
 \label{eq:setup-polarization-vectors}
\end{equation}
where orthogonality to $k_\mu$ follows from the antisymmetry properties of $\bar F$ and its dual.
Using~\eqref{eq:setup-leading-probe-field} then gives
\begin{equation}
 \bar F^{\alpha\beta}f_{\alpha\beta}
 \simeq-2i\mathcal A(\epsilon\cdot V_{(2)})e^{i\varphi},\qquad
 \widetilde{\bar F}^{\alpha\beta}f_{\alpha\beta}
 \simeq-2i\mathcal A(\epsilon\cdot V_{(1)})e^{i\varphi}.
\end{equation}
The nonlinear terms therefore act on the projections of the probe
polarization along $V_{(1)}$ and $V_{(2)}$. This makes them a natural
basis for identifying the physical polarization modes once the
background is specified.

Finally, using $k^2=\eta^{\mu\nu}k_\mu k_\nu$ and working at leading WKB order, the linearized probe equation \eqref{eq:setup-linearized-probe} becomes
\begin{equation}
 \begin{aligned}
 0={}&\bar{\mathcal L}_S\bigl(k^2\epsilon^\nu-k^\nu k\cdot\epsilon\bigr)\\[2pt]
 &-\bar{\mathcal L}_{PP}(\epsilon\cdot V_{(1)})V_{(1)}^\nu
   -\bar{\mathcal L}_{SS}(\epsilon\cdot V_{(2)})V_{(2)}^\nu\\[2pt]
 &-\bar{\mathcal L}_{SP}
   \bigl[(\epsilon\cdot V_{(1)})V_{(2)}^\nu
         +(\epsilon\cdot V_{(2)})V_{(1)}^\nu\bigr].
 \end{aligned}
 \label{eq:setup-principal-equation}
\end{equation}
The term proportional to $\bar{\mathcal L}_P$ drops out because $k_\mu\widetilde f^{\mu\nu}=0$ by the Bianchi identity.

We now specialize to the purely electric background, for which
$\bar P=0$. Parity invariance gives $\bar{\mathcal L}_{SP}=0$, so
the mixed terms in~\eqref{eq:setup-principal-equation} vanish. The
vectors also satisfy $V_{(1)}\cdot V_{(2)}=0$ when $\bar P=0$.
When $E\ne0$, and assuming nonradial\footnote{
Exactly radial propagation requires a separate choice of polarization
basis.}
 propagation, choosing
$\epsilon_{(i)}^\mu\propto V_{(i)}^\mu$ therefore diagonalizes the
probe equation. The two physical modes then obey \cite{Novello:2000,Obukhov:2002} the following scalar characteristic equations\footnote{The full dispersion relation is quartic in $k_\mu$
and is often called the Fresnel equation. The two quadratic equations
\eqref{eq:setup-polarizations} are its polarization factors~\cite{Obukhov:2002,Schellstede:2016}.},  
\begin{equation}
 \begin{aligned}
 \epsilon_{(1)}^\mu\propto V_{(1)}^\mu:
 &\qquad \bar{\mathcal L}_S k^2-\bar{\mathcal L}_{PP}V_{(1)}^2=0,\\[4pt]
 \epsilon_{(2)}^\mu\propto V_{(2)}^\mu:
 &\qquad \bar{\mathcal L}_S k^2-\bar{\mathcal L}_{SS}V_{(2)}^2=0.
 \end{aligned}
 \label{eq:setup-polarizations}
\end{equation}
For a ray propagating in the plane
$z=0$, the probe electric field associated with mode 1 points along the $z$ direction, while that of mode 2 lies in the $(x,y)$ plane.

In general, the two characteristic equations define
distinct optical cones for the two polarizations, which
therefore propagate with different phase velocities.
This is the phenomenon of vacuum \emph{birefringence}.
While the characteristic equations determine the allowed
phases, the evolution of the amplitudes is governed by
the transport equations at the next order in the WKB
expansion.

To evaluate these equations, we choose a local orthonormal frame with
one spatial direction along the background radial electric field and the other two tangent to the sphere $r=\mathrm{constant}$. Let
$k_{\mathrm{tan}}$ be the magnitude of the tangential wave co-vector,
so $k^2=-k_t^2+k_r^2+k_{\mathrm{tan}}^2$. The background field
$\bar F_{rt}=E$ has components only in the $(t,r)$ plane, whereas
its dual has components only in the two tangential directions.
The contractions~\eqref{eq:setup-polarization-vectors} therefore give
\begin{equation}  
 \begin{aligned}
 V_{(2)}^2&=E^2(k_t^2-k_r^2),\\
 V_{(1)}^2&=E^2 k_{\mathrm{tan}}^2
          =V_{(2)}^2+2\bar S k^2,
 \qquad 2\bar S=E^2.
 \end{aligned}
\end{equation}
On the scattering plane, $k_{\mathrm{tan}}^2=k_\theta^2/r^2$.
Substituting into~\eqref{eq:setup-polarizations}, and dividing the
mode-1 equation by $\bar{\mathcal L}_S-E^2\bar{\mathcal L}_{PP}$
and the mode-2 equation by $\bar{\mathcal L}_S$, gives
\begin{equation}
 \begin{gathered}
 -(1+W_i)k_t^2+(1+W_i)k_r^2+\frac{k_\theta^2}{r^2}=0,\\[4pt]
 \text{where} \quad W_1(r)=\frac{2\bar S\,\bar{\mathcal L}_{PP}}
                  {\bar{\mathcal L}_S-2\bar S\,\bar{\mathcal L}_{PP}}\, ,
 \qquad
 W_2(r)=\frac{2\bar S\,\bar{\mathcal L}_{SS}}{\bar{\mathcal L}_S}\, .
 \end{gathered}
 \label{eq:setup-characteristics}
\end{equation}
The functions $W_i$ encode the optical response of the two polarization modes.
Their radial dependence follows from the background field through
$\bar S(r)=E^2(r)/2$. 
We work on the nondegenerate branch
connected to Maxwell theory, with $\bar{\mathcal L}_S>0$ and $1+W_i>0$ along the ray.

It is well known \cite{Obukhov:2002,Schellstede:2016} that each quadratic characteristic equation in \eqref{eq:setup-characteristics} defines an effective \emph{optical metric}
$G_{i, \,\mu\nu}$ through
\begin{equation}
 G_i^{\mu\nu}k_\mu k_\nu=0 \, .
 \label{charmetric}
\end{equation}
Since multiplying this equation by a smooth positive function doesn't affect its solutions, 
the optical
metric is determined only up to a conformal factor. 
Thus, for convenience we divide~\eqref{eq:setup-characteristics} by $1+W_i$, which sets
$G_i^{tt}=-1$ and $G_i^{rr}=1$. On the scattering plane the angular
component is $G_i^{\theta\theta}=1/[r^2(1+W_i)]$. Restoring the
two angular directions and inverting then gives
\begin{equation}
 ds_{\mathrm{opt},i}^2
 =G_{i,\mu\nu}\,dx^\mu dx^\nu
 =-dt^2+dr^2+C_i(r)\,d\Omega_2^2,\qquad
 C_i(r)=r^2[1+W_i(r)] \, ,
 \label{eq:setup-optical-metric}
\end{equation}
where $d\Omega_2^2$ is the metric on the unit sphere, which reduces to
$d\theta^2$ on the scattering
plane. 
The null geodesics of the optical metric describe  the trajectories of the polarization modes.
In Section~\ref{sec:general-time-delay} we will use the associated
Hamilton--Jacobi equation to determine their scattering phase and time
delay.

Finally, it is important to distinguish this short-wavelength approximation from the expansion
of the Lagrangian in field strength. The former suppresses derivatives
of slowly varying quantities in the probe equation; the latter truncates
powers of the background invariants. For an EFT with a mass scale $M$ which suppresses operators with  derivatives of the flux (which we have omitted),
we require a perturbative
window of the form~\cite{CarrilloGonzalez:2023}
\begin{equation}
 \frac{|\bar S|}{\kappa^2}\ll1,\qquad
 \frac{|\bar P|}{\kappa^2}\ll1,\qquad
 \ell_{\mathrm{bg}}^{-1}\ll\Omega\ll M.
 \label{eq:setup-eft-window}
\end{equation}
These conditions must hold along the probes' trajectory, with the
Wilson coefficient hierarchy respected and all relevant local momenta
and gradients below the derivative cutoff. 
Exact Born-Infeld results below retain the full
dependence on the invariants within the $\mathcal{L}(S,P)$ class of theories, but still use geometric
optics.

\subsection{Boost to the laboratory frame}
\label{sec:setup-shockwave}

We now describe the same scattering process in a laboratory frame
$(T,X,Y,Z)$, in which the source moves toward increasing $X$ with speed
$\beta$ and the incident probe travels towards decreasing $X$. 
Since in the source frame
the background is static
and the
scattering problem is simpler to solve, we calculate the
scattering data in that frame, and use a Lorentz transformation to  
express
the results in the laboratory frame. Below we give the transformation of the
background and the probe phase at finite boost $\beta$.
We take the infinite boost limit $\beta\to1$ only afterwards.

The two coordinate systems are related by
\begin{equation}
 \begin{gathered}
 t=\gamma(T-\beta X),\qquad x=\gamma(X-\beta T),\qquad
 y=Y,\quad z=Z,\\[4pt]
 \gamma=(1-\beta^2)^{-1/2},\qquad
 u=T-X,\qquad v=T+X,\\[4pt]
 ds_{\mathrm{Mink}}^2=-du\,dv+d\rho^2+\rho^2d\phi^2 \, ,
 \end{gathered}
 \label{eq:setup-boost}
\end{equation}
where we have also introduced light-cone coordinates $u$ and $v$.
The transverse coordinate and the incident impact parameter are unchanged by the boost.
We introduce the positive Doppler factor $\Lambda_\beta$ and express
the source-frame coordinates in terms of $u$ and $v$,
\begin{equation}
 \begin{gathered}
 \Lambda_\beta\equiv\gamma(1+\beta)
 =\sqrt{\frac{1+\beta}{1-\beta}},\qquad
 \alpha^2\equiv1-\beta,\\[4pt]
 t=\frac{\Lambda_\beta u+\Lambda_\beta^{-1}v}{2},\qquad
 x=\frac{-\Lambda_\beta u+\Lambda_\beta^{-1}v}{2},\\[4pt]
 r^2=\rho^2+\frac{\Lambda_\beta^2}{4}
       \left(u-\frac{v}{\Lambda_\beta^2}\right)^2 \, .
 \end{gathered}
 \label{eq:setup-null-boost}
\end{equation}
In the ultrarelativistic limit $\beta\to 1$, we have $\alpha\to0$ and
$\Lambda_\beta\sim\sqrt2/\alpha$. Thus,  
at fixed $v$ and $\rho$, the last line of~\eqref{eq:setup-null-boost}
shows that the electromagnetic background profile  is centered at
$u_c=v/\Lambda_\beta^2$, corresponding to $x=0$. 
Changing $v$ shifts
the position of this center.
Note that a source-frame longitudinal interval of width $\Delta x$ corresponds
to a width $\Delta u=2\Delta x/\Lambda_\beta$ in the laboratory frame.  
Thus, as the boost increases and $\alpha\to 0$, 
the profile becomes narrower and its center approaches
$u=0$.

We transform the two-form $\bar F=E\,dr\wedge dt$
using the same relations and obtain~\cite{Bicak:2006}
\begin{equation}
 \bar F=-\frac{E(r)}{2r}\left[
   x\,du\wedge dv+\Lambda_\beta\rho\,du\wedge d\rho
                   +\Lambda_\beta^{-1}\rho\,dv\wedge d\rho\right]\, .
 \label{eq:setup-boosted-field}
\end{equation}
Note that in the laboratory frame the background has both
electric and magnetic components. Nevertheless, $\bar S$ and $\bar P$
are Lorentz scalars, so their values at a given event agree in the two
frames (since the
laboratory electric and magnetic fields are orthogonal, $\bar P$ remains zero even though the magnetic field is nonzero).
Since the probe equation is covariant, we can obtain the characteristic equation in the boosted electric and magnetic background by expressing the source-frame result in laboratory coordinates. The functions $W_i(\bar S)$ retain their form, since they depend only  on the Lorentz scalar $\bar S$. We therefore substitute $r=r(u,v,\rho)$ and transform the components of the wave covector, as we now show explicitly.

The incoming phase can be written in either frame as
\begin{equation}
 \varphi_{\mathrm{in}}=-\Omega(t+x)=-\omega v,
 \qquad \omega \equiv \frac{\Omega}{\Lambda_\beta},
\end{equation}
where we used $t+x=\Lambda_\beta^{-1}v$. Here $\Omega$ and $\omega$
are the incoming probe frequencies in the source and laboratory frames,
respectively. During the interaction, we write the phase for each
polarization as
\begin{equation}
 \varphi_i=-\omega[v+\psi_i(u,v,\rho)] \, ,
 \label{eq:setup-boosted-phase}
\end{equation}
where the correction $\psi_i$ has dimensions of length and vanishes in the
incoming region. 
Because of the rotational symmetry of the background, we take 
$\partial_\phi\varphi_i=0$.
For each mode, $k^{(i)}_\mu=\partial_\mu\varphi_i$ transforms as a covector, since $\varphi_i$ is a scalar. We suppress the mode index on $k_\mu$ below.
Since in the source frame the background is stationary, the optical metric for each polarization is independent of $t$. As a result, $-k_t$ is conserved along each ray followed by the polarization and equals its incident value $\Omega$.
Thus, we have
\begin{equation}
 \begin{aligned}
 k_t&=\Lambda_\beta^{-1}k_u+\Lambda_\beta k_v=-\Omega,\\[3pt]
 k_x&=-\Lambda_\beta^{-1}k_u+\Lambda_\beta k_v,\qquad
 k_r=\frac{xk_x+\rho k_\rho}{r}.
 \end{aligned}
 \label{eq:setup-boosted-covector}
\end{equation}
Note that conservation of energy in the source frame fixes a combination of
$k_u$ and $k_v$, rather than either component separately\footnote{Note that, working at finite boost, if we substitute~\eqref{eq:setup-boosted-phase} into the first
line of \eqref{eq:setup-boosted-covector} and use $\omega \, \Lambda_\beta = \Omega$, we obtain $ \partial_u\psi_i+\Lambda_\beta^2\partial_v\psi_i=0$.
Thus, any correction $\psi_i$ that varies with $u$ must also vary with $v$. This motivates our ansatz in~\eqref{eq:setup-boosted-phase}.}.
We also retain the transverse component
$k_\rho=-\omega\partial_\rho\psi_i$, which describes the deflection
of the probe.

Finally, note that the characteristic
equation~\eqref{eq:setup-characteristics} can be written as 
\begin{equation}
 0=k^2-W_i(r)(k_t^2-k_r^2)\,, \qquad \text{where} \qquad
 k^2=-k_t^2+k_r^2+\frac{k_\theta^2}{r^2} \, .
\end{equation}
The Minkowski contraction $k^2$ is a scalar. In the laboratory null coordinates $g^{uv}=g^{vu}=-2$ and $k_\phi=0$, so $k^2=-4k_u k_v+k_\rho^2$. 
For the remaining term, we can use the substitutions~\eqref{eq:setup-boosted-covector} above to rewrite \eqref{eq:setup-characteristics} in the following form,
\begin{equation}
 -4k_uk_v+k_\rho^2
 -W_i(r)\left[k_t^2-\frac{(xk_x+\rho k_\rho)^2}{r^2}\right]=0 \, ,
 \label{eq:setup-boosted-characteristics}
\end{equation}
with the term proportional
to $W_i$ accounting for the interaction with the background. 
We stress that \eqref{eq:setup-boosted-characteristics} is equivalent
to the source-frame characteristic equation at any finite boost
and provides the starting point for the ultrarelativistic limit\footnote{
In the ultrarelativistic limit and keeping only the leading four derivative corrections to Maxwell theory, \eqref{eq:setup-boosted-characteristics} takes the schematic form of 
\begin{equation}
 k_u k_v-\tfrac14 k_\rho^2
 \;\simeq\; -\Delta v_{i}^{\mathrm{shock}}(\rho;\beta)
                 \,\delta(u)\,k_v^2 \, ,
 \label{eq:impulsive-characteristic}
\end{equation}
with the delta function representing the narrow shock wave profile we discussed below \eqref{eq:setup-null-boost}. The $\Delta v$ prefactor would then be analogous to the time delay computed in~\cite{Cremonini:2023,Cremonini:2024lxn}.}.

\subsection{Ultrarelativistic limit and charge rescaling}
\label{sec:setup-finite-shock}

In ultrarelativistic shockwave calculations, source parameters such as the mass are
often rescaled with the boost, to keep the energy finite. For charged
backgrounds, the standard ``scaling'' prescription keeps $\gamma q^2$
fixed (see e.g. the discussion in~\cite{Cremonini:2023}).
Since so far our scattering calculation has kept the charge arbitrary, 
here we want to 
examine 
this particular scaling limit.

We take the limit keeping the Wilson coefficients and the  transverse distance
$\rho>0$ fixed. In terms of $\alpha^2=1-\beta$, the charge scaling and the
resulting power counting are
\begin{equation}
 \begin{gathered}
 q^2=\frac{4q_0^2}{\gamma}
 \underset{\alpha\to0}{\sim}4\sqrt{2}\,q_0^2\alpha,
 \qquad q_0\ \hbox{fixed},\\[3pt]
 \Lambda_\beta\sim\frac{\sqrt{2}}{\alpha},\qquad
 \Lambda_\beta q^{2n}=O(\alpha^{n-1}),\qquad n\geq1.
 \end{gathered}
 \label{eq:setup-shock-scaling-revised}
\end{equation}
Here $q_0$ fixes the strength of the limiting shock.\footnote{The factor
of four matches the conventions in~\cite{Cremonini:2023}: its
potential is $\frac{-2q_{\mathrm{ref}}}{r}$, whereas ours is $\frac{-q}{r}$, so
$q=2q_{\mathrm{ref}}$.}

As we will see, the integrated optical profile  contains one factor of $\Lambda_\beta$,
which grows as $1/\alpha$. 
In the leading term of the time delay, this growth is balanced
by $q^2\sim\alpha$, leaving $\Lambda_\beta q^2\to8q_0^2$. Each additional
power of $q^2$ then introduces a further suppression: the $q^4$ and $q^6$
contributions vanish as $\alpha$ and $\alpha^2$, respectively.
Consequently, \emph{only the leading nonlinear contribution survives},
while the higher-order finite-charge corrections disappear in this limit.

Although the source-frame field becomes weak as $q\to0$ at fixed
$\rho>0$, the boost leaves a finite integrated optical response,
concentrated near $u=0$. The resulting shock therefore probes the
weak-field limit of the theory. In particular, nonlinear terms that
affect scattering at finite charge need not contribute to this limiting
response.

The limit must also respect the approximation used for the probe.
For an EFT interpretation, we keep the source-frame frequency $\Omega$
within the window~\eqref{eq:setup-eft-window}; the laboratory frequency
must then scale as $\omega=\Omega/\Lambda_\beta$.
In Section~\ref{sec:time-delay}, 
we will compute the delay at fixed charge and 
use~\eqref{eq:setup-shock-scaling-revised}
only when we specialize to the finite-strength shock.

\section{Time Delays and Deflection}
\label{sec:time-delay}

In Section~\ref{sec:setup-optics} we derived the optical metric governing the propagation of each polarization. 
We now use this metric to compute the scattering phase, i.e., the phase shift 
acquired by the probe relative to free propagation in Maxwell 
theory. We work at fixed charge, taking into account both the 
nonlinear corrections to the background electric field and the 
deflection of the probe. This allows us to capture higher-order 
contributions to the time delay that would otherwise disappear 
in the charge scaling limit of Section~\ref{sec:setup-finite-shock}.

We begin in the rest frame of the source, where the fact that the background is static and spherically symmetric 
allows us to express the 
scattering phase in terms of radial integrals. 
We use the scattering phase to determine both the time delay and the deflection angle of the probe, and then express our results in the laboratory frame.
We apply this general framework 
first to the bottom-up theory and then to Born-Infeld theory, 
retaining in the latter case the full nonlinear dependence on the 
background field. Throughout this section we work at leading order 
in the geometric optics approximation.

\subsection{Observables from the scattering phase}
\label{sec:general-time-delay}

We now use the characteristic equation~\eqref{charmetric} to determine
the phase and trajectory of the probe.
Since $k_\mu=\partial_\mu\varphi_i$, this equation
takes the Hamilton--Jacobi form~\cite{Schellstede:2016,Perlick:2018}, 
\begin{equation}
 \mathcal H_i(x,k)\equiv\frac12G_i^{\mu\nu}(x)k_\mu k_\nu,
 \qquad \mathcal H_i(x,\partial\varphi_i)=0 \, ,
 \label{eq:ray-hamiltonian}
\end{equation}
where $G_i^{\mu\nu}$ is the inverse of~\eqref{eq:setup-optical-metric}.
The condition $\mathcal H_i=0$ imposes the optical null constraint; the
source-frame photon energy is instead $-k_t$.
The associated Hamilton equations
\begin{equation}
 \frac{dx^\mu}{d\lambda}=\frac{\partial\mathcal H_i}{\partial k_\mu}
 =G_i^{\mu\nu}k_\nu \, ,
 \qquad
 \frac{dk_\mu}{d\lambda}=-\frac{\partial\mathcal H_i}{\partial x^\mu} \, ,
 \label{eq:hamilton-equations}
\end{equation}
determine the position and wave covector along the ray, and
$\lambda$ is an affine parameter along the null geodesics of the optical metric.
To see how the second
equation in~\eqref{eq:hamilton-equations} follows from the phase equation, we
differentiate $\mathcal H_i(x,\partial\varphi_i)=0$ with respect to $x^\mu$
and use $\partial_\mu k_\nu=\partial_\nu k_\mu$, together with the first equation in~\eqref{eq:hamilton-equations}. This gives
\begin{equation}
 \begin{aligned}
 0&=\frac{\partial\mathcal H_i}{\partial x^\mu}
   +\frac{\partial\mathcal H_i}{\partial k_\nu}\partial_\nu k_\mu
   =\frac{\partial\mathcal H_i}{\partial x^\mu}
   +\frac{dk_\mu}{d\lambda} \, .
 \end{aligned}
 \label{eq:characteristic-flow}
\end{equation}
These curves are the \emph{bicharacteristics} -- the  null geodesics of the optical metric~\cite{Perlick:2000,Schellstede:2016} -- and 
describe the motion of the photon in the effective geometry.
We use the conformal representative~\eqref{eq:setup-optical-metric} throughout the calculation.

In the source frame, the Hamiltonian is independent of $t$ and
$\theta$, so their conjugate momenta $-\Omega$ and $J$ are conserved\footnote{Here $J$ is the angular momentum normal to the scattering plane.}, 
\begin{equation}
 \Omega=-k_t,\qquad J=k_\theta,
 \qquad \frac{d\Omega}{d\lambda}=\frac{dJ}{d\lambda}=0.
 \label{eq:conserved-quantities}
\end{equation}
With $\Omega$ and $J$ fixed, only the radial momentum remains to be determined.
Using $C_i(r)$ from~\eqref{eq:setup-optical-metric}, the null constraint becomes
\begin{equation}
 \mathcal H_i=\frac12\left[-\Omega^2+k_r^2+\frac{J^2}{C_i(r)}\right]=0 \, ,
 \label{eq:radial-constraint}
\end{equation}
with the background
contributing through the angular
momentum barrier $J^2/C_i(r)$.
Conservation of $\Omega$ and $J$ allows us to separate the
phase~\cite{Perlick:2000} as
\begin{equation}
 \varphi_{i,\pm}(t,r,\theta;\Omega,J)
 =-\Omega t+J\theta+\mathcal S_{i,\pm}(r;\Omega,J) \, ,
 \label{eq:separated-phase}
\end{equation}
where $\mathcal S_{i,\pm}$ denotes the radial contribution.
The temporal and angular dependence are therefore fixed, leaving
a radial equation to solve at fixed $(\Omega,J)$.

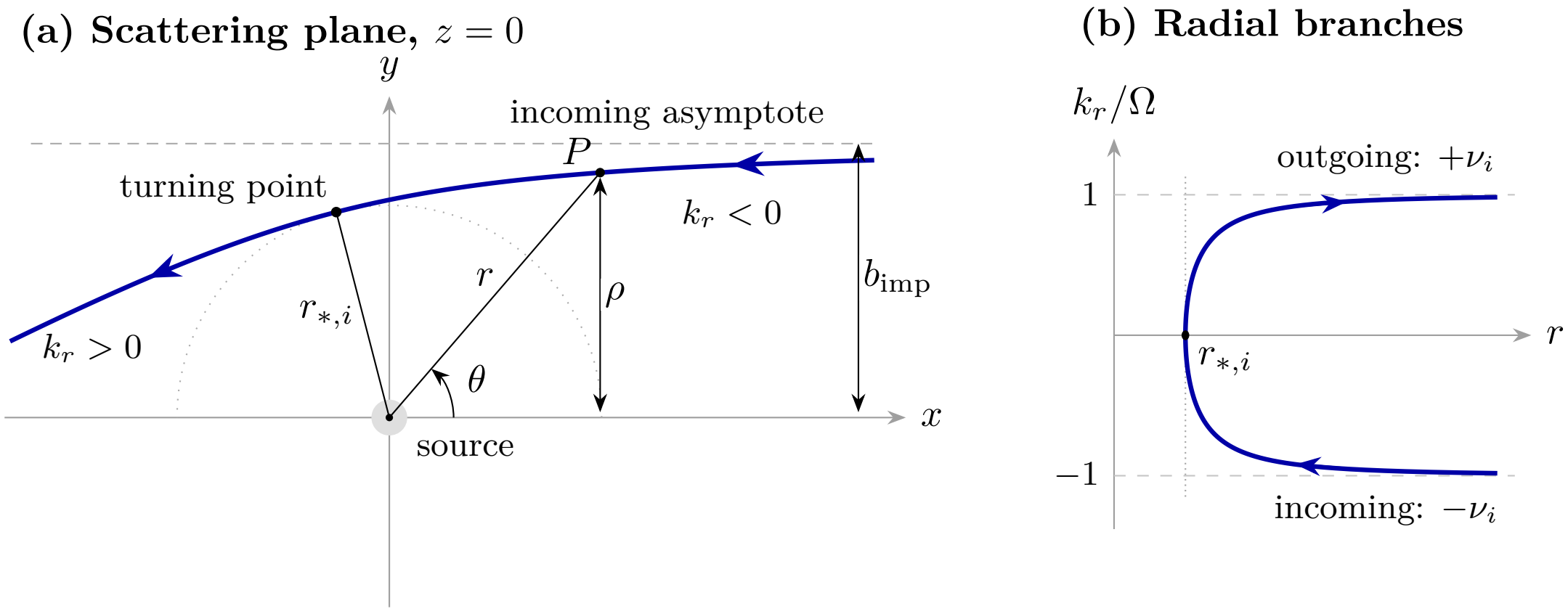
\begin{figure}[t]
\centering
\begin{tikzpicture}[font=\small,>=Stealth]
 \begin{scope}[x=0.96cm,y=0.96cm]
  \node[anchor=west,font=\small\bfseries] at (-3.65,3.65) {(a) Scattering plane, $z=0$};
  \draw[->,gray!75] (-3.65,0)--(4.9,0) node[right,black] {$x$};
  \draw[->,gray!75] (0,-1.8)--(0,3.05) node[above,black] {$y$};
  \draw[densely dashed,gray!65] (-3.4,2.6)--(4.65,2.6);
  \node[anchor=west,font=\footnotesize,fill=white,inner sep=1pt] at (1.1,2.87)
       {incoming asymptote};
  \draw[dotted,gray!65] (2.01395,0) arc[start angle=0,end angle=180,radius=2.01395];
  \fill[gray!25] (0,0) circle[radius=0.17];
  \fill (0,0) circle[radius=0.035];
  \node[below right,font=\footnotesize] at (0.12,-0.08) {source};
  \draw[very thick,blue!65!black,
    postaction={decorate},decoration={markings,
    mark=at position 0.16 with {\arrow{Stealth}},
    mark=at position 0.83 with {\arrow{Stealth}}}]
    plot[domain=4.6:-3.6,samples=160,variable=\q]
    ({\q},{(sqrt(15)*\q+39-sqrt(15*\q*\q+5.2*sqrt(15)*\q+101.4))/14});
  \coordinate (P) at (2,2.32461);
  \draw[thin] (0,0)--(P) node[pos=0.52,above left,inner sep=1pt] {$r$};
  \fill (P) circle[radius=0.045];
  \node[above left,inner sep=2pt] at (P) {$P$};
  \draw[<->,thin] (2,0.05)--(2,2.28)
       node[midway,right,fill=white,inner sep=1pt] {$\rho$};
  \draw[->,thin] (0.61,0) arc[start angle=0,end angle=49.293,radius=0.61];
  \node at (0.83,0.37) {$\theta$};
  \draw[<->,thin] (4.45,0.05)--(4.45,2.6)
       node[midway,right,fill=white,inner sep=1pt] {$\bimp$};
  \draw[thin] (0,0)--(-0.50349,1.95)
       node[pos=0.50,left,inner sep=2pt] {$r_{*,i}$};
  \fill (-0.50349,1.95) circle[radius=0.05];
  \node[above left,font=\footnotesize,inner sep=2pt] at (-0.50349,1.95)
       {turning point};
  \node[font=\footnotesize] at (3.25,1.94) {$k_r<0$};
  \node[font=\footnotesize] at (-2.82,0.66) {$k_r>0$};
 \end{scope}
 \begin{scope}[shift={(6.6cm,0.75cm)},x=1cm,y=1.28cm]
  \node[anchor=west,font=\small\bfseries] at (-0.45,2.2) {(b) Radial branches};
  \draw[->,gray!75] (0,-1.38)--(0,1.4) node[above,black] {$k_r/\Omega$};
  \draw[->,gray!75] (0,0)--(3.8,0) node[right,black] {$r$};
  \draw[densely dotted,gray!70] (0.65,-1.15)--(0.65,1.15);
  \draw[dashed,gray!45] (0,1)--(3.65,1);
  \draw[dashed,gray!45] (0,-1)--(3.65,-1);
  \node[left,font=\footnotesize] at (0,1) {$1$};
  \node[left,font=\footnotesize] at (0,-1) {$-1$};
  \draw[very thick,blue!65!black,domain=0:1.384,samples=70,variable=\a]
    plot ({0.65/cos(\a r)},{sin(\a r)});
  \draw[very thick,blue!65!black,domain=0:1.384,samples=70,variable=\a]
    plot ({0.65/cos(\a r)},{-sin(\a r)});
  \draw[->,thick,blue!65!black] (1.65,0.919)--(2.12,0.950);
  \draw[->,thick,blue!65!black] (2.12,-0.950)--(1.65,-0.919);
  \fill (0.65,0) circle[radius=0.035];
  \node[below right,inner sep=3pt] at (0.65,0) {$r_{*,i}$};
  \node[font=\footnotesize,fill=white,inner sep=1pt] at (2.48,1.25) {outgoing: $+\nu_i$};
  \node[font=\footnotesize,fill=white,inner sep=1pt] at (2.48,-1.25) {incoming: $-\nu_i$};
 \end{scope}
\end{tikzpicture}
\caption{The incident impact parameter $\bimp$, the instantaneous transverse
 distance $\rho$, and the closest-approach radius $r_{*,i}$ are distinct.
 In (a), $P$ is a point on the ray and $r$ joins it to the source. The dotted
 arc is $r=r_{*,i}$. An inward-bending trajectory is shown for illustration.
 In (b), the incoming and outgoing radial momenta join at $k_r=0$.
 Both panels are schematic.}
\label{fig:ray-geometry}
\end{figure}

It is useful to pause here to clarify how the choice of $J$ is
related to the incident plane wave. The latter is a superposition of
angular momentum modes. In the geometric optics limit, specifying the
impact parameter of an incident ray selects the corresponding value of
$J$. Indeed, evaluating $J=xk_y-yk_x$ on the incoming asymptote, where
$k_x=-\Omega$, $k_y=0$ and $y=\bimp$, gives\begin{equation}
 J=xk_y-yk_x=\Omega\bimp \, .
 \label{eq:impact-parameter}
\end{equation}
In particular, as the ray bends, $\rho$ varies while $J/\Omega$ remains
fixed (see figure~\ref{fig:ray-geometry}(a) for an illustration of our setup).

Substituting the separated phase into the radial constraint gives
\begin{equation}
 k_r=\frac{d\mathcal S_{i,\pm}}{dr}=\pm\Omega\nu_i(r),
 \qquad
 \nu_i(r)\equiv\sqrt{1-\frac{\bimp^2}{C_i(r)}}.
 \label{eq:radial-momentum}
\end{equation}
For the chosen optical metric, the Hamilton equations give
$dr/d\lambda=k_r$ and $dt/d\lambda=\Omega$, so
$dr/dt=\pm\nu_i(r)$. Thus $\nu_i$ is the magnitude of the radial
velocity in source-frame time. The minus sign describes the
incoming part of the trajectory, on which the distance $r$ from the
source decreases, and the plus sign describes the outgoing part,
on which it increases. These two branches are shown in
figure~\ref{fig:ray-geometry}(b).

For an incoming ray that first approaches the source and then
escapes to infinity, the radial distance decreases until the point
of closest approach and then increases again. The minimum radius
is the \emph{turning point} $r_{*,i}$ determined by requiring the radial
momentum $k_r$ to vanish:
\begin{equation}
 C_i(r_{*,i})=\bimp^2,\qquad k_r(r_{*,i})=0 \, .
 \label{eq:turning-point}
\end{equation}
The angular motion continues through this point, so the photon
follows a smooth trajectory; only its radial motion changes from
inward to outward.
We consider trajectories that remain outside the source and within
the region where the optical description is valid. If
\eqref{eq:turning-point} has several roots, a ray arriving from
infinity encounters the largest one first. We choose this root,
with $\nu_i^2(r)\geq0$ for $r\geq r_{*,i}$, and assume
$C_i'(r_{*,i})>0$. This is a simple turning point, through which
the radial momentum changes from negative to positive.
The limiting case $C_i'(r_{*,i})=0$ can instead describe a critical
ray that approaches a circular orbit asymptotically, and requires
a separate treatment.
We also exclude trajectories that reach the source without turning. 

Having identified the turning point, we obtain the radial action
$\mathcal S_{i,\pm}$ by integrating $k_r$,
\begin{equation}
 \mathcal S_{i,\pm}(r;\Omega,J)
 =\pm\Omega\int_{r_{*,i}}^r ds\,
 \sqrt{1-\frac{\bimp^2}{C_i(s)}}.
 \label{eq:radial-action}
\end{equation}
Choosing the turning point as the lower limit ensures that the
radial contributions to the phase vanish there for both the
incoming and outgoing branches. Substituting the resulting radial
action into~\eqref{eq:separated-phase} then determines the full
phase of the probe, up to an overall constant fixed by the
incoming wave.
The Hamilton equations also determine the corresponding trajectory:
\begin{equation}
 \frac{dt}{d\lambda}=\Omega,\qquad
 \frac{dr}{dt}=\pm\nu_i(r),\qquad
 \frac{d\theta}{dt}=\frac{\bimp}{C_i(r)}.
 \label{eq:ray-velocities}
\end{equation}
In Maxwell theory, $C_i=r^2$ and $r_*=\bimp$, and these equations
describe a straight ray. The nonlinear interactions change both
the trajectory and its closest-approach radius. Both effects are
included in the radial action through $C_i(r)$ and the lower
limit $r_{*,i}$.

To isolate the effect of the nonlinear interactions, we compare
the outgoing phase of the probe in the NLED theories with its Maxwell counterpart,
after matching the incoming phases at a large radius $R$.
We carry out this comparison at fixed $(\Omega,J)$, and hence
at the same incident impact parameter.
 Following the WKB
analysis of~\cite{CarrilloGonzalez:2023}, we denote the outgoing radial
actions in the two cases by $A_i(R)$ and $A_0(R)$, respectively,
\begin{equation}
 \begin{aligned}
 A_i(R;\Omega,J) &= \Omega\int_{r_{*,i}}^R dr\,
        \sqrt{1-\frac{\bimp^2}{C_i(r)}},\\[2pt]
 A_0(R;\Omega,J) &= \Omega\int_{\bimp}^R dr\,
        \sqrt{1-\frac{\bimp^2}{r^2}}.
 \end{aligned}
 \label{eq:regulated-actions}
\end{equation}
Here $A_i(R)=\mathcal S_{i,+}(R)$, while $A_0$ is its Maxwell
counterpart. Although the incident data agree, the two rays have
different turning points, so the integrals start at different
radii. A perturbative calculation must account for this shift
of the lower endpoint as well as the change in the integrand.

At fixed $(\Omega,J)$, the temporal and angular factors $-\Omega t+J\theta$ in the
separated solutions are common to the interacting and free solutions.
Their relative scattering phase is therefore determined
by the radial actions. 
At $r=R$, 
the radial
part of the phase changes from $-A_i(R)$ to $A_i(R)$ between the
incoming and outgoing branches. Thus, once we have matched the incoming
waves, the outgoing wave acquires an additional phase
$2[A_i(R)-A_0(R)]$ relative to the Maxwell solution. Taking $R$ to
infinity then gives the following scattering phase\footnote{We use the convention $\mathsf S_i=e^{i\delta_i}$,
so that our $\delta_i$ is twice the phase shift in the usual
partial-wave convention $\mathsf S_\ell=e^{2i\delta_\ell}$.
The constant phase arising from WKB matching at a simple
turning point is common to both the interacting and Maxwell
solutions and therefore cancels in the subtraction.},
\begin{equation}
 \delta_i(\Omega,J)
 \equiv2\lim_{R\to\infty}
 \bigl[A_i(R;\Omega,J)-A_0(R;\Omega,J)\bigr]
 =\Omega\mathcal D_i(\bimp).
 \label{eq:scattering-phase}
\end{equation}
The function $\mathcal D_i$ contains the background dependence:
\begin{equation}
 \mathcal D_i(\bimp)=2\lim_{R\to\infty}\left[
  \int_{r_{*,i}}^R dr\,\sqrt{1-\frac{\bimp^2}{C_i(r)}}
  -\int_{\bimp}^R dr\,\sqrt{1-\frac{\bimp^2}{r^2}}
 \right].
 \label{eq:delay-integral}
\end{equation}
Each integral diverges linearly with $R$. However, the divergent contributions cancel upon evaluating both integrals at the same large radius. Indeed, for the backgrounds considered here, $W_i=O(r^{-4})$, and the difference between the two integrands falls off as $r^{-6}$, ensuring convergence.
Thus $\mathcal D_i$ has dimensions of length, measures the
interaction phase per unit frequency, and vanishes in Maxwell
theory.

We now use the scattering phase $\delta_i$ to extract the time delay
experienced by the probe. To see how the two are related,
consider
an incident wave packet 
centered at frequency $\Omega$ and at
fixed impact parameter $\bimp$. Relative to free propagation, each frequency component
acquires an additional phase $\delta_i$. Since $\delta_i=\Omega\mathcal D_i(\bimp)$,
the time-dependent factor of each Fourier component is modified to
\begin{equation}
 e^{-i\Omega t}\longrightarrow
 e^{-i\Omega t+i\delta_i}
 =e^{-i\Omega[t-\mathcal D_i(\bimp)]}\, .
\end{equation}
Thus, at fixed impact parameter the scattering phase corresponds to a shift of the time argument in this factor
$t\to t-\Delta t_i$, with the associated time delay given by
\begin{equation}
 \Delta t_i(\bimp)
\equiv\left.\frac{\partial\delta_i}{\partial\Omega}\right|_{\bimp}
 =\mathcal D_i(\bimp).
 \label{eq:phase-time-delay}
\end{equation}
Note that keeping $\bimp$ fixed requires the angular momentum
$J=\Omega\bimp$ to vary proportionally to the frequency.
Positive $\mathcal D_i$ gives a delay in this prescription,
while negative $\mathcal D_i$ gives an advance.
In the forward eikonal regime, this is the usual time delay at fixed impact parameter~\cite{AccettulliHuber:2020,CarrilloGonzalez:2023}.

The scattering phase also encodes information about the
deflection of the probe as it propagates through the background
electric field. Indeed, while its derivative with respect to
frequency at fixed impact parameter determines the time delay,
its derivative with respect to angular momentum at fixed
frequency determines the \emph{deflection angle} $\Theta_i$.
Along a straight Maxwell ray, the polar angle $\theta$
changes by $\pi$. We define $\Theta_i$ as the difference between
the total angle swept out by the interacting ray and this Maxwell
value, so that the total angular displacement is $\pi+\Theta_i$.
With this convention, $\Theta_i>0$ corresponds to bending towards
the source, as in figure~\ref{fig:ray-geometry}(a), and
$\Theta_i<0$ to bending away from it.
Differentiating the scattering phase with respect to $J$ at
fixed $\Omega$, and keeping the charge and couplings fixed,
we obtain
\begin{equation}
 \Theta_i(\bimp)
 =-\left.\frac{\partial\delta_i}{\partial J}\right|_\Omega
 =-\frac{d\mathcal D_i}{d\bimp}
 =2\int_{r_{*,i}}^\infty
       \frac{\bimp\,dr}{C_i(r)\nu_i(r)}-\pi\, .
 \label{eq:deflection-angle}
\end{equation}
Note that although the turning point $r_{*,i}$ depends on $J$,
the corresponding boundary term vanishes since the radial
momentum is zero there, $k_r(r_{*,i})=0$.
The same expression can be obtained directly from the equations
of motion by integrating $d\theta/dr=\pm\bimp/(C_i\nu_i)$ along
the incoming and outgoing branches of the trajectory and
subtracting the Maxwell contribution $\pi$.
An immediate consequence of~\eqref{eq:deflection-angle} is that
the deflection angle is entirely determined by the dependence
of the time delay on the impact parameter. In particular, if
the time delay increases as the impact parameter decreases,
the probe is deflected towards the source.

Having computed the deflection angle, we can now ask how the
time delay $\Delta t_i$ extracted from the scattering phase
is related to the additional time the probe spends in the
vicinity of the source. To address this question, we surround
the source by a sphere of radius $R$ and consider two rays
with the same incident impact parameter, one propagating in
the nonlinear theory and the other in Maxwell theory.
Since the nonlinear interactions deflect the probe, the two
rays will in general exit the sphere at different points.
We define the \emph{radial transit delay} $\tau_i$ as the
difference between the times the two rays spend inside the
sphere, in the limit $R\to\infty$. Using
$dt/dr=\pm1/\nu_i(r)$, we find that the time elapsed between
the incoming and outgoing crossings of the sphere is
$2\int_{r_{*,i}}^R dr/\nu_i(r)$ for the interacting ray and
$2\sqrt{R^2-\bimp^2}$ for the Maxwell ray. Thus, we obtain (cf.~\cite{Chen:2021bvg})
\begin{equation}
 \begin{aligned}
 \tau_i(\bimp)
 &\equiv \left.\frac{\partial\delta_i}{\partial\Omega}\right|_J\\[2pt]
 &=2\lim_{R\to\infty}\left[
       \int_{r_{*,i}}^R\frac{dr}{\nu_i(r)}
       -\sqrt{R^2-\bimp^2}\right]\\[2pt]
 &=\mathcal D_i(\bimp)+\bimp\Theta_i(\bimp).
 \end{aligned}
 \label{eq:radial-time-delay}
\end{equation}
Interestingly, the difference between the two delays $\tau_i$ and $\Delta t_i$
is determined entirely by the deflection angle,
$\tau_i-\Delta t_i=\bimp\Theta_i$. In particular, whenever
the probe is deflected towards the source, the radial transit
delay exceeds the time delay extracted at fixed impact
parameter.
As we will see in Section~\ref{sec:born-infeld-time-delay}, the time spent
near the source can become arbitrarily large even when the time delay
remains finite.

Finally, we translate our results to the laboratory frame.
Recall from Section~\ref{sec:setup-shockwave} that the incident
phase in this frame is $-\omega v$, with
$\Omega=\Lambda_\beta\omega$. Since both the scattering phase
and the incident impact parameter are invariant under the
boost, we obtain
\begin{equation}
 \begin{aligned}
 \delta_i &= \omega\Lambda_\beta\mathcal D_i(\bimp)\, ,\\[2pt]
 \Delta v_i
 &\equiv
 \left.\frac{\partial\delta_i}{\partial\omega}\right|_{\bimp,\beta}
 =\Lambda_\beta\mathcal D_i(\bimp)
 =\Lambda_\beta\Delta t_i\, .
 \end{aligned}
 \label{eq:boosted-phase-delay}
\end{equation}
Here $\Delta v_i$ (the shift in the null coordinate $v$) denotes the time delay in the laboratory
frame at fixed impact parameter. 
It is important to stress that~\eqref{eq:boosted-phase-delay}
holds at arbitrary finite boost. In particular, if we keep
the charge of the source fixed as we take the ultrarelativistic
limit $\beta\to1$, the time delay grows as $\Lambda_\beta$,
with all orders in the weak-field expansion enhanced by the
same factor. As we will see explicitly below, the situation
is considerably different if we simultaneously rescale the
charge of the source as prescribed in
Section~\ref{sec:setup-finite-shock}. In this case the time
delay remains finite, but only the leading nonlinear correction
to Maxwell theory survives.

The deflection angle can also be readily expressed in
laboratory variables. 
Indeed, boosting the asymptotic four-momentum of the
outgoing probe, we find that the deflection angle in the
laboratory frame is given by
\begin{equation}
 \tan\frac{\Theta_i^{\rm lab}}{2}
 =\Lambda_\beta\tan\frac{\Theta_i}{2}\, .
 \label{eq:boosted-deflection}
\end{equation}
For small deflections in both frames, this reduces to
$\Theta_i^{\rm lab}\simeq\Lambda_\beta\Theta_i
=-d\Delta v_i/d\bimp$.
Finally, recall that the radial transit delay $\tau_i$ was
defined by comparing the times spent by the two rays inside
a sphere at rest with respect to the source. Since the rays
generally exit the sphere at different points, a boost mixes
the difference in their exit times with the spatial separation
of the exit points. For this reason, we will restrict our
discussion of the radial transit delay to the rest frame of
the source.
We now apply these general results to the bottom-up theory
and to Born-Infeld theory.

\subsection{Bottom-up EFT}
\label{sec:bottom-up-time-delay}

We now use~\eqref{eq:delay-integral} to compute the
 time delay in the bottom-up theory~\eqref{eq:setup-bottom-up}.
For convenience, we repeat here the 
Lagrangian written explicitly in terms of $F$ and $\Tilde{F}$ (as opposed to $S$ and $P$)\footnote{Since $F\cdot F=-4S$ and $F\cdot\widetilde F=-4P$, each
monomial of degree $m$ in the two contractions acquires a factor $(-4)^m$
in the invariant basis. Thus $\beta_1=-4b_1$,
$(\beta_2,\beta_3)=16(b_2,b_3)$, $(\beta_4,\beta_6)=-64(b_4,b_5)$,
and $(\beta_8,\beta_{10},\beta_{12})=256(b_6,b_7,b_8)$.}, retaining terms up to eight derivatives\footnote{Here derivatives come only from the field strength and its powers. Operators with additional derivatives of $F$ are not included.}:
\begin{equation}
 \begin{aligned}
 \mathcal L={}&b_1(F\cdot F)
 +\frac{1}{\kappa^2}\Bigl(b_2(F\cdot F)^2
                         +b_3(F\cdot\widetilde F)^2\Bigr)\\[2pt]
 &+\frac{1}{\kappa^4}\Bigl(b_4(F\cdot F)^3
                         +b_5(F\cdot F)(F\cdot\widetilde F)^2\Bigr)\\[2pt]
 &+\frac{1}{\kappa^6}\Bigl(b_6(F\cdot F)^4
                         +b_7(F\cdot F)^2(F\cdot\widetilde F)^2
                         +b_8(F\cdot\widetilde F)^4\Bigr)
 +O(\kappa^{-8}).
 \end{aligned}
 \label{eq:eft-lagrangian}
\end{equation}
For now we keep $b_1<0$ explicit; recall that for  canonical Maxwell normalization 
$b_1=-1/4$.
We consider rays in the weak-field region, $q^2/(\kappa^2\bimp^4)\ll1$. 
The Wilson coefficients $b_i$ must also be such that the expansions of the
background electric field and of both optical functions $W_i$ remain
perturbative along the entire ray.

The first correction that we must take into account is to the electric field of the source, i.e. we need to ensure that our background solution actually solves the full EFT, to the order needed for the time delay.
With $q$ fixed by the Coulomb tail, Gauss' law~\eqref{eq:setup-background}
reads $r^2E\bar{\mathcal L}_S=-4b_1q$. In the gauge $\bar A=A_t(r)\,dt$ with
$A_t(\infty)=0$, it gives
\begin{equation}
 \begin{aligned}
 E(r)&=\frac{q}{r^2}+\frac{4b_2q^3}{b_1\kappa^2r^6}
 +\frac{12(4b_2^2-b_1b_4)q^5}{b_1^2\kappa^4r^{10}}
 +O(\kappa^{-6}),\\[2pt]
 A_t(r)&=-\frac{q}{r}-\frac{4b_2q^3}{5b_1\kappa^2r^5}
 -\frac{4(4b_2^2-b_1b_4)q^5}{3b_1^2\kappa^4r^9}
 +O(\kappa^{-6}).
 \end{aligned}
 \label{eq:eft-background}
\end{equation}
These background terms suffice for the computation of the delay through $\kappa^{-6}$,
since the optical corrections themselves start at $\kappa^{-2}$.
Next, we substitute the background field~\eqref{eq:eft-background} into the functions $W_i$ introduced in~\eqref{eq:setup-characteristics}, evaluated at $\bar S=E^2/2$ and $\bar P=0$, to obtain the optical response of each polarization.
We find\footnote{In the calculation we have kept terms through order $\kappa^{-6}$,
but we display only the first two orders here for brevity. It is straightforward to compute additional higher order terms.}:
\begin{equation}
 \begin{gathered}
 W_i(r)=\frac{w_{i,1}}{\kappa^2r^4}
        +\frac{w_{i,2}}{\kappa^4r^8}+O(\kappa^{-6}),\\[2pt]
 w_{1,1}=-\frac{8b_3q^2}{b_1},\qquad
 w_{2,1}=-\frac{8b_2q^2}{b_1},\\[2pt]
 w_{1,2}=\frac{16q^4}{b_1^2}(b_1b_5-6b_2b_3+4b_3^2),\qquad
 w_{2,2}=\frac{48q^4}{b_1^2}(b_1b_4-2b_2^2).
 \end{gathered}
 \label{eq:eft-optical-coefficients}
\end{equation}
The optical response determines the angular part of the effective metric through $C_i(r)=r^2[1+W_i(r)]$, as in~\eqref{eq:setup-optical-metric}. Thus the expansion of $W_i$ fixes both the radial momentum and the point of closest approach. In particular, substituting this expansion into the \emph{turning point} condition~\eqref{eq:turning-point} gives the following,
\begin{equation}
 \frac{r_{*,i}}{\bimp}
 =1-\frac{w_{i,1}}{2\kappa^2\bimp^4}
 -\frac{5w_{i,1}^2+4w_{i,2}}{8\kappa^4\bimp^8}
 +O(\kappa^{-6}).
 \label{eq:eft-turning-point}
\end{equation}
The lower limit in~\eqref{eq:delay-integral} depends on the interactions
through the turning point $r_{*,i}$. To include this dependence before
expanding, we change variables to $s=\sqrt{C_i(r)}$. The turning-point
condition then fixes the lower limit at $s=\bimp$, independently of the
couplings, and the delay~\eqref{eq:delay-integral} takes the form
\begin{equation}
 \mathcal D_i=2\int_{\bimp}^{\infty}ds\,
 \left(\frac{dr}{ds}-1\right)\sqrt{1-\frac{\bimp^2}{s^2}}.
 \label{eq:eft-fixed-endpoint}
\end{equation}
We solve $s^2=r^2[1+W_i(r)]$ perturbatively for $r(s)$ through
order $\kappa^{-6}$. Differentiating this relation and integrating
\eqref{eq:eft-fixed-endpoint} term by term then gives the source-frame time delays, 
\begin{equation}
 \begin{aligned}
 \mathcal D_1={}&\frac{q^2}{\kappa^2\bimp^3} \Biggl[-\frac{3\pi b_3}{2b_1}
 +\frac{35\pi(b_1b_5-6b_2b_3+9b_3^2)}{16 \, b_1^2}
       \frac{q^2}{\kappa^2\bimp^4}\\
 &-\frac{231\pi\mathcal Q_1}{64b_1^3}
       \frac{q^4}{\kappa^4\bimp^{8}}+\mathcal{O}\left(\frac{q^6}{\kappa^6\bimp^{12}}\right) \Biggr]\, , \\[3pt]
 \mathcal D_2={}& \frac{q^2}{\kappa^2\bimp^3} \Biggl[  -\frac{3\pi b_2}{2b_1}
 +\frac{35\pi(3b_1b_4-b_2^2)}{16b_1^2}
       \frac{q^2}{\kappa^2\bimp^4}\\
 &-\frac{693\pi(2b_1^2b_6+5b_1b_2b_4-6b_2^3)}{64b_1^3}
       \frac{q^4}{\kappa^4\bimp^{8}}+\mathcal{O}\left(\frac{q^6}{\kappa^6\bimp^{12}}\right) \Biggr]\, , 
 \end{aligned}
 \label{eq:eft-phase-delays}
\end{equation}
where
\begin{equation}
 \begin{aligned}
 \mathcal Q_1={}&b_1^2b_7-10b_1b_2b_5-9b_1b_3b_4+26b_1b_3b_5\\
 &+48b_2^2b_3-156b_2b_3^2+130b_3^3 \, .
 \end{aligned}
 \label{eq:eft-cubic-polynomial}
\end{equation}
Note that the time delays are not sensitive to $b_8$. Indeed, 
the $b_8$ interaction is $\propto P^4/\kappa^6$. It is independent of
$S$, and its contribution to $\mathcal L_{PP}$ is
$\propto P^2$, which vanishes on the purely electric background
$\bar P=0$. 

Using~\eqref{eq:boosted-phase-delay}, the time delays $\Delta v_{i}$ in the lab frame at fixed charge and finite boost are then given by
\begin{equation}
\label{finaltimedelays}
 \begin{aligned}
\Delta v_{i} = \Lambda_\beta \mathcal D_i.
 \end{aligned}
\end{equation}
In the infinite-boost limit, $\Lambda_\beta\sim\sqrt{2}/\alpha$, 
with $\alpha^2=1-\beta\to0$, and thus the time delays $\Delta v_i$ diverge, while 
$\Delta v_{i}/\Lambda_\beta=\mathcal D_i$ stay finite.

To obtain a \emph{finite} shift $\Delta v$, on the other hand, we can consider 
a family of sources
whose charge decreases as the boost increases, with
$\gamma q^2=4q_0^2$ held fixed, as in
\eqref{eq:setup-shock-scaling-revised}. 
Since the leading time delay is proportional
to $\Lambda_\beta q^2 \longrightarrow8q_0^2$, this charge scaling compensates the growth in $\Delta v$ with the
boost, leading to the following finite results, 
\begin{equation}
 \begin{aligned}
 \text{scaling limit:} \quad 
 \lim_{\beta\to1}
 \bigl(\Delta v_{1},\Delta v_{2}\bigr)
 =-\frac{12\pi q_0^2}{b_1\kappa^2\bimp^3}
       (b_3,b_2).
 \end{aligned}
 \label{eq:timedelay-finite-shock}
\end{equation}
In this 
particular scaling limit only the leading four-field contribution survives: the terms proportional
to $q^4$ and $q^6$ vanish as $\gamma^{-1}$ and $\gamma^{-2}$, respectively.
The higher-order terms in~\eqref{eq:eft-phase-delays} thus describe
corrections at finite charge, which this scaling limit removes.
Since $b_1<0$ and $\Lambda_\beta>0$, requiring the leading delay \eqref{eq:timedelay-finite-shock} to be non-negative
for both polarizations gives
\begin{equation}
 b_2\geq0,\qquad b_3\geq0.
 \label{eq:eft-leading-bounds}
\end{equation}
These are the familiar four-photon positivity conditions, consistent
with dispersive and background-causality arguments~\cite{Adams:2006}
and charged-shockwave calculations~\cite{Cremonini:2023}.

Let us now return to our main result for the time delays at
fixed charge,~\eqref{eq:eft-phase-delays}, and examine more closely
the origin of the various contributions at $\mathcal{O}(\kappa^{-4})$.
At leading order in the EFT expansion, it suffices to evaluate
the optical functions $W_i$ on the Maxwell background,
$E=q/r^2$, and
compute the time delay along the unperturbed straight-line trajectory of
the probe. At the next order, however, both the electric field
of the source and the trajectory of the probe receive
corrections which must be taken into account.

More precisely, there are three distinct contributions to the
time delay at $\mathcal{O}(\kappa^{-4})$. The first comes from
expanding the optical functions $W_i$ to $\mathcal{O}(\kappa^{-4})$,
while keeping the background electric field and the trajectory
of the probe fixed at their Maxwell values. In addition to the
direct contribution of the six-field operators in the action, controlled by
$b_4$ and $b_5$, this gives rise to terms quadratic in the
four-field couplings $b_2$ and $b_3$, which arise from
expanding the ratios in~\eqref{eq:setup-characteristics}.
The second contribution comes from following the probe along its deflected
trajectory in the leading-order optical metric, rather than along a straight
line, and working consistently to second order in $w_{i,1}$. It includes the
shift in the point of closest approach.
Finally, the third contribution arises from evaluating the
leading order optical response on the corrected electric
field~\eqref{eq:eft-background}. Since the latter differs from
the Coulomb field at $\mathcal{O}(\kappa^{-2})$, its effect on the
time delay first appears at order $\mathcal{O}(\kappa^{-4})$.

To make these contributions explicit, we decompose the $\mathcal{O}(\kappa^{-4})$ coefficients in 
\eqref{eq:eft-phase-delays}
as follows, 
\begin{equation}
 \begin{aligned}
 b_1b_5-6b_2b_3+9b_3^2
 &=\underbrace{b_1b_5-2b_2b_3+4b_3^2}
                _{\text{Maxwell background}}
   +\underbrace{5b_3^2}_{\text{probe trajectory}}
   -\underbrace{4b_2b_3}_{\text{background correction}},\\[4pt]
 3b_1b_4-b_2^2
 &=\underbrace{3b_1b_4-2b_2^2}
                _{\text{Maxwell background}}
   +\underbrace{5b_2^2}_{\text{probe trajectory}}
   -\underbrace{4b_2^2}_{\text{background correction}}.
 \end{aligned}
 \label{eq:eft-six-field-split}
\end{equation}
Interestingly, the corrections to the trajectory of the probe
always increase the time delay, while those to the electric
field of the source decrease it whenever $b_2,b_3\geq0$.
Since all three contributions enter at the same order in
the EFT expansion, neglecting any one of them would be inconsistent. As we will see in the
next subsection, in Born-Infeld theory the first and third
contributions cancel exactly, leaving only the correction
due to the trajectory of the probe.

Having identified the various contributions to the time delay
at order $\kappa^{-4}$, it is natural to ask whether we can
use our results to constrain the coefficients $b_4$ and $b_5$
of the six-derivative operators, in analogy with the constraints
on $b_2$ and $b_3$ obtained at leading order. The difficulty,
however, is that causality constrains the sign of the total
time delay, rather than that of the individual terms in its
perturbative expansion. In particular, when the leading order
contribution is positive, a negative correction at order
$\kappa^{-4}$ can decrease the time delay without giving rise
to a time advance. Thus, the sign of this correction alone
does not yield independent bounds on $b_4$ and $b_5$.

To obtain such bounds, one would need to identify a regime
in which the probe experiences a time advance, while remaining
within the regime of validity of the EFT and the geometric
optics approximation. Moreover, the time advance must be
large enough to be resolved by the probe~\cite{CarrilloGonzalez:2023}.
In our setup, this amounts to requiring
\begin{equation}
    -\Omega\Delta t_i\gtrsim 1\, , \qquad
    \ell_{\mathrm{bg}}^{-1}\ll\Omega\ll M \, .
\end{equation}
Note that although the boost enhances the magnitude of the
time advance by a factor of $\Lambda_\beta$, the frequency
of the probe in the laboratory frame is reduced by the same
factor. Thus, the condition for resolving a time advance is
independent of the boost, since
$\omega\Delta v_i=\Omega\Delta t_i$.

Recall that the interaction phase is
$\delta_i(\Omega,J)=\Omega\mathcal D_i(J/\Omega)$.
As we saw in~\eqref{eq:deflection-angle}
and~\eqref{eq:radial-time-delay}, its derivatives with respect
to the angular momentum and the frequency determine the deflection
angle and the radial transit delay, respectively. Using our results
for the time delays~\eqref{eq:eft-phase-delays}, and introducing
$\chi=q^2/(\kappa^2\bimp^4)$ for convenience, we obtain
\begin{equation}
 \begin{aligned}
 \Theta_1={}&-\frac{9\pi b_3}{2b_1}\chi
 +\frac{245\pi(b_1b_5-6b_2b_3+9b_3^2)}{16b_1^2}\chi^2
 -\frac{2541\pi\mathcal Q_1}{64b_1^3}\chi^3+O(\chi^4),\\[3pt]
 \Theta_2={}&-\frac{9\pi b_2}{2b_1}\chi
 +\frac{245\pi(3b_1b_4-b_2^2)}{16b_1^2}\chi^2-\frac{7623\pi(2b_1^2b_6+5b_1b_2b_4-6b_2^3)}{64b_1^3}\chi^3
 +O(\chi^4),\\[6pt]
 \frac{\tau_1}{\bimp}={}&-\frac{6\pi b_3}{b_1}\chi
  +\frac{35\pi(b_1b_5-6b_2b_3+9b_3^2)}{2b_1^2}\chi^2
  -\frac{693\pi\mathcal Q_1}{16b_1^3}\chi^3+O(\chi^4),\\[3pt]
 \frac{\tau_2}{\bimp}={}&-\frac{6\pi b_2}{b_1}\chi
  +\frac{35\pi(3b_1b_4-b_2^2)}{2b_1^2}\chi^2 -\frac{2079\pi(2b_1^2b_6+5b_1b_2b_4-6b_2^3)}
 {16b_1^3}\chi^3+O(\chi^4),
 \end{aligned}
 \label{eq:eft-deflection-expansion}
\end{equation}
where $\mathcal Q_1$ is given in~\eqref{eq:eft-cubic-polynomial}.
We will discuss the general structure of these quantities in Section~\ref{sec:result-discussions}.

\subsection{Born-Infeld theory}
\label{sec:born-infeld-time-delay}

We now turn to Born-Infeld theory, where the propagation of
electromagnetic perturbations in the background of a charged
source has been studied extensively (see e.g. \cite{Kim:BIdeflection,BeltranJimenez:2024BI}).
In particular, the optical geometry and the associated
deflection of light were analyzed in detail
in~\cite{BeltranJimenez:2024BI}.
Our interest here is in computing the time delays (and deflection) experienced
by the probe without
resorting to a weak-field expansion -- this is possible because for BI the electric field and the optical metric are known exactly. Moreover, by comparing
the exact Born-Infeld result with the perturbative analysis
of Section~\ref{sec:bottom-up-time-delay}, we will be able to
identify an interesting cancellation between the different
contributions to the time delay, which, as we will see,
extends to a much broader class of nonlinear theories.

 
For convenience, we repeat
the Lagrangian~\eqref{eq:setup-born-infeld}:
\begin{equation}
 \mathcal L_{\mathrm{BI}}
 =b^2\left(1-\sqrt{1-\frac{2S}{b^2}-\frac{P^2}{b^4}}\right).
 \label{eq:bi-lagrangian}
\end{equation}
Here $b>0$ denotes the Born-Infeld field-strength scale.  
We keep the same Coulomb normalization and
boundary condition for the potential as in the preceding subsection.
On a purely electric background 
$\bar{\mathcal L}_S=(1-E^2/b^2)^{-1/2}$, and Gauss' law becomes
\begin{equation}
\frac{r^2E}{\sqrt{1-E^2/b^2}}=q.
\end{equation}
Solving for $E$ and imposing $A_t(\infty)=0$
then gives \cite{Bicak:2006} the following \emph{exact} background,  
\begin{equation}
 \begin{gathered}
 E(r)=\frac{q}{\sqrt{r^4+r_{\mathrm{BI}}^4}},\qquad
 A_t(r)=-\int_r^\infty\frac{q\,ds}{\sqrt{s^4+r_{\mathrm{BI}}^4}},\qquad r_{\mathrm{BI}}\equiv\left(\frac{q^2}{b^2}\right)^{1/4}\, ,
 \end{gathered}
 \label{eq:bi-background}
\end{equation}
where the scale $r_{\mathrm{BI}}$ separates the approximately Coulombic region
$r\gg r_{\mathrm{BI}}$ from the region where nonlinear corrections to
the sourced field become important.

Substitution into the characteristic equation gives
\begin{equation}
 \begin{aligned}
 W_1(r)=W_2(r)&=\frac{E^2}{b^2-E^2}
              =\frac{r_{\mathrm{BI}}^4}{r^4},\\[2pt]
 C_1(r)=C_2(r)&\equiv C_{\mathrm{BI}}(r)
              =r^2+\frac{r_{\mathrm{BI}}^4}{r^2}.
 \end{aligned}
 \label{eq:bi-optics}
\end{equation}
%
As expected from the absence of birefringence in Born-Infeld
theory~\cite{Obukhov:2002,Russo:2023}, the two polarizations
propagate on the same optical metric ($W_1=W_2$). Thus, for the same incident
data they follow the same trajectory and acquire the same scattering
phase. We will suppress the polarization index in what follows and
write $\Delta t_{\mathrm{BI}}\equiv\mathcal D_{\mathrm{BI}}$ for
the common time delay at fixed impact parameter. Notice also that,
despite the nonlinear dependence of $E$ on $q$, the optical function
$W_{\mathrm{BI}}$ is exactly linear in $q^2$. We will return to
the implications of this observation for the weak-field expansion.

Recall that the \emph{turning point} is fixed by $C_{\mathrm{BI}}(r_*)=\bimp^2$.
The angular function $C_{\mathrm{BI}}$
has a minimum $2r_{\mathrm{BI}}^2$ at $r=r_{\mathrm{BI}}$.
As a result, the turning-point equation has two distinct positive roots
when $\bimp>\sqrt{2}\,r_{\mathrm{BI}}$: 
\begin{equation}
 \begin{gathered}
 r_\pm^2=\frac12\left(\bimp^2
              \pm\sqrt{\bimp^4-4r_{\mathrm{BI}}^4}\right)\, .
 \end{gathered}
 \label{eq:bi-turning-point}
\end{equation}
Note that only the larger root is accessible to a ray incident from infinity.
Indeed, the radial velocity defined in~\eqref{eq:radial-momentum}
satisfies
\begin{equation}
    \begin{aligned}
        \nu_{\mathrm{BI}}^2(r)=
 \frac{(r^2-r_+^2)(r^2-r_-^2)}{r^4+r_{\mathrm{BI}}^4}\, ,
    \end{aligned}
\end{equation}
which is negative between the two roots. We thus take $r_*=r_+$
and require that $r_+$ lie outside the source. As we decrease the
impact parameter, the two roots approach one another and coincide at
$r=r_{\mathrm{BI}}$ for $\bimp=b_c\equiv\sqrt{2}\,r_{\mathrm{BI}}$.
Provided the exterior solution extends to this radius, the maximum
of $J^2/C_{\mathrm{BI}}$ there corresponds to an unstable circular
orbit. The critical ray approaches this orbit asymptotically, while
for $\bimp<b_c$ the ray reaches the source without turning around.

We restrict our attention to rays with $\bimp>b_c$ which turn
around outside the source. Substituting~\eqref{eq:bi-optics}
into~\eqref{eq:delay-integral}, we obtain the following expression
for the time delay in the rest frame of the source,
\begin{equation}
 \mathcal D_{\mathrm{BI}}
 =2\lim_{R\to\infty}\left[
   \int_{r_+}^{R}
    \sqrt{\frac{r^4-\bimp^2r^2+r_{\mathrm{BI}}^4}
                {r^4+r_{\mathrm{BI}}^4}}\,dr
   -\int_{\bimp}^{R}\sqrt{1-\frac{\bimp^2}{r^2}}\,dr
                       \right].
 \label{eq:bi-delay-exact}
\end{equation}
This includes the full nonlinear background and the change
in the probe trajectory, within the geometric optics approximation. 
We can determine the sign of~\eqref{eq:bi-delay-exact} without
evaluating either integral -- and without having to perform a weak-field expansion. Indeed, for $q\ne0$ the optical radius
$s=\sqrt{C_{\mathrm{BI}}(r)}$ satisfies
\begin{equation}
 0<\frac{ds}{dr}
 =\frac{1-r_{\mathrm{BI}}^4/r^4}{\sqrt{1+r_{\mathrm{BI}}^4/r^4}}<1
 \qquad (r\geq r_+>r_{\mathrm{BI}}).
\end{equation}
Since $dr/ds>1$,
the time delay $\mathcal{D}_{\mathrm{BI}}$ is an integral of a positive function.
The same function also determines the deflection angle and
radial transit delay. Using~\eqref{eq:eft-fixed-endpoint},
\eqref{eq:deflection-angle} and~\eqref{eq:radial-time-delay}, we obtain
\begin{equation}
 \begin{aligned}
 \mathcal D_{\mathrm{BI}}
 &=2\int_{\bimp}^{\infty}
       \left(\frac{dr}{ds}-1\right)
       \sqrt{1-\frac{\bimp^2}{s^2}}\,ds>0,\\[3pt]
 \Theta_{\mathrm{BI}}
 &=2\bimp\int_{\bimp}^{\infty}
       \frac{dr/ds-1}{s^2\sqrt{1-\bimp^2/s^2}}\,ds>0,\\[3pt]
 \tau_{\mathrm{BI}}
 &=\mathcal D_{\mathrm{BI}}+\bimp\Theta_{\mathrm{BI}}>0.
 \end{aligned}
 \label{eq:bi-positive-delays}
\end{equation}
Notice that it also follows immediately
that
\begin{equation}
    \begin{aligned}
        \tau_{\mathrm{BI}}>\Delta t_{\mathrm{BI}}>0 .
    \end{aligned}
\end{equation}
In particular, since $\Theta_{\mathrm{BI}}=-d\Delta t_{\mathrm{BI}}/d\bimp$,
the time delay increases monotonically as we decrease the impact
parameter. In the Maxwell limit $b\to\infty$ at fixed $q$ and $\bimp$,
$s\to r$ and all three quantities vanish (the ray approaches the straight Maxwell trajectory).

It is natural to ask whether the time delay grows without
bound as the impact parameter approaches its critical value
$b_c$. To address this question, we assume that the unstable
circular orbit lies outside the source. As $\bimp\to b_c^+$,
the probe winds around the source an increasing number of
times before escaping to infinity, while at $\bimp=b_c$
it approaches the circular orbit asymptotically.
To understand the behavior of the two time delays in this
limit, note that at $\bimp=b_c$ the two roots of
$\nu_{\mathrm{BI}}^2$ coincide, so that
\begin{equation}
 \nu_{\mathrm{BI}}(r)
 =\frac{r^2-r_{\mathrm{BI}}^2}{\sqrt{r^4+r_{\mathrm{BI}}^4}}
 \simeq\frac{\sqrt{2}}{r_{\mathrm{BI}}}(r-r_{\mathrm{BI}})
 \qquad (r\to r_{\mathrm{BI}}^+).
\end{equation}
Since the radial velocity vanishes linearly as the probe
approaches the circular orbit, the integrals determining
the radial transit delay and the deflection angle, both
of which contain a factor of $1/\nu_{\mathrm{BI}}$, diverge
logarithmically. The time delay $\Delta t_{\mathrm{BI}}$,
on the other hand, is determined by the radial action,
whose integrand is proportional to $\nu_{\mathrm{BI}}$
and therefore vanishes at the circular orbit. Thus,
even though the probe spends an arbitrarily long time
in the vicinity of the source, the time delay extracted
from the scattering phase at fixed impact parameter
remains finite.
Equivalently, from~\eqref{eq:radial-time-delay} one can see that
the logarithmic divergences in $\tau_{\mathrm{BI}}$ and
$\bimp\Theta_{\mathrm{BI}}$ must cancel in the combination
$\Delta t_{\mathrm{BI}}=\tau_{\mathrm{BI}}-\bimp\Theta_{\mathrm{BI}}$.

We now turn to the opposite regime, $\bimp\gg r_{\mathrm{BI}}$,
where we can make contact with the bottom-up calculation of
the previous subsection. In this regime the probe travels
through a region in which the electric field is weak compared
to the Born-Infeld scale $b$, and the time delay admits an
expansion in powers of the dimensionless parameter
\begin{equation}
    \zeta\equiv\frac{r_{\mathrm{BI}}^4}{\bimp^4}
             =\frac{q^2}{b^2\bimp^4} \,.
\end{equation}
The advantage of working with the optical radius $s$ is that
the turning point is always located at $s=\bimp$, independently
of the strength of the interactions. We can therefore expand
$dr/ds$ in powers of $r_{\mathrm{BI}}^4/s^4$ and integrate
term by term, obtaining
\begin{equation}
 \mathcal D_{\mathrm{BI}}
 =\bimp\left[\frac{3\pi}{16}\zeta
             +\frac{175\pi}{1024}\zeta^2
             +\frac{4851\pi}{16384}\zeta^3+O(\zeta^4)\right].
 \label{eq:bi-delay-expansion}
\end{equation}
While the truncation of the expansion at this order is
justified for $\zeta\ll1$, the exact expression for the time
delay holds over the entire range $0\leq\zeta<1/4$
corresponding to $\bimp>b_c$, provided the turning point
lies outside the source.

As a check on the bottom-up calculation, we can identify the
coefficients $b_i$ in~\eqref{eq:eft-lagrangian} by expanding the
Born-Infeld action through eighth order in the field strength.
Appropriately identifying the couplings $\kappa=b$, we have
\begin{equation}
 \begin{gathered}
  b_1=-\frac14,\qquad b_2=b_3=\frac1{32},\qquad b_4=b_5=-\frac1{128},\\[2pt]
 b_6=\frac5{2048},\qquad b_7=\frac3{1024},\qquad b_8=\frac1{2048}.
 \end{gathered}
 \label{eq:bi-wilson-coefficients}
\end{equation}
Substituting these values into~\eqref{eq:eft-phase-delays}, we
recover the first three terms in~\eqref{eq:bi-delay-expansion}
independently for each polarization.

The time delay also gives explicit weak-field expressions for the
deflection angle and radial transit delay. 
At fixed charge and
Born-Infeld scale, $d\zeta/d\bimp=-4\zeta/\bimp$, so
$\Theta_{\mathrm{BI}}=-d\mathcal D_{\mathrm{BI}}/d\bimp$ and
$\tau_{\mathrm{BI}}=\mathcal D_{\mathrm{BI}}+\bimp\Theta_{\mathrm{BI}}$
give
\begin{equation}
 \begin{aligned}
 \Theta_{\mathrm{BI}}
 &=\frac{9\pi}{16}\zeta
   +\frac{1225\pi}{1024}\zeta^2
   +\frac{53361\pi}{16384}\zeta^3+O(\zeta^4),\\[3pt]
 \tau_{\mathrm{BI}}
 &=\bimp\left[\frac{3\pi}{4}\zeta
   +\frac{175\pi}{128}\zeta^2
   +\frac{14553\pi}{4096}\zeta^3+O(\zeta^4)\right].
 \end{aligned}
 \label{eq:bi-deflection-transit-expansion}
\end{equation}

Born-Infeld theory also illustrates the origin of the
higher-order corrections to the time delay. 
While the exact
optical function $W_{\mathrm{BI}}=r_{\mathrm{BI}}^4/r^4$ is
linear in $q^2$ at fixed $r$, the time delay contains
arbitrarily high powers of $\zeta$. At quadratic order, the
three contributions in~\eqref{eq:eft-six-field-split} become
\begin{equation}
 \left.\frac{\mathcal D_{\mathrm{BI}}}{\bimp}\right|_{O(\zeta^2)}
 =\frac{\pi\zeta^2}{1024}\left(
 \underbrace{140}_{\text{Maxwell background}}
 +\underbrace{175}_{\text{probe trajectory}}
 -\underbrace{140}_{\text{background correction}}\right).
 \label{eq:bi-quadratic-split}
\end{equation}
Notice that the first and third terms cancel exactly,
so that the entire correction at this order comes from the
middle term.
To understand the origin of this cancellation, let $X=q^2/(b^2r^4)$. Using~\eqref{eq:bi-background},
we find
\begin{equation}
 W_{\mathrm{BI}}
 =\frac{E^2}{b^2}+\frac{E^4}{b^4}+\ldots
 =(X-X^2)+X^2+O(X^3)\,.
\end{equation}
Thus, the nonlinear correction to the electric field in the
first term cancels the second term evaluated on the Maxwell
background. 
The entire quadratic correction to the time delay
is therefore determined by the trajectory of the probe in the
leading-order optical geometry, including its deflection and the
shift in its turning point.
In fact, since $W_{\mathrm{BI}}=X$ exactly, this cancellation
persists to all orders, and all higher powers of $\zeta$ arise
from the nonlinear dependence of the radial momentum and
the turning point on $W_{\mathrm{BI}}$.

As we will see in Section~\ref{sec:result-discussions}, this cancellation is
not special to Born-Infeld theory: at the first subleading order in the
weak-field expansion, it occurs in every analytic self-dual theory.

Finally, using~\eqref{eq:boosted-phase-delay}, we obtain the
time delay in the laboratory frame, which is the same for
both polarizations,
\begin{equation}
 \Delta v_{\mathrm{BI}}\equiv\Delta v_1=\Delta v_2
 =\Lambda_\beta\mathcal D_{\mathrm{BI}}
 \underset{\alpha\to0}{\sim}
 \frac{\sqrt{2}}{\alpha}\mathcal D_{\mathrm{BI}}\,.
 \label{eq:bi-boosted-delay}
\end{equation}
At fixed charge, all terms in the weak-field expansion
\eqref{eq:bi-delay-expansion} acquire the same boost factor,
so that their relative contributions to the time delay
remain unchanged in the ultrarelativistic limit.

If instead we scale the charge according to
\eqref{eq:setup-shock-scaling-revised}, keeping
$\gamma q^2=4q_0^2$ fixed, the expansion parameter
$\zeta$ vanishes as $\alpha\to0$. Since $\zeta\propto\alpha$,
a term of order $\zeta^n$ in the source-frame time delay
contributes at order $\alpha^{n-1}$ in the laboratory frame.
Thus, only the leading term survives the ultrarelativistic
limit, yielding the finite time delay
\begin{equation}
 \lim_{\beta\to1}\Delta v_{\mathrm{BI}}
 =\frac{3\pi q_0^2}{2b^2\bimp^3}\,,
 \label{eq:bi-finite-shock}
\end{equation}
in agreement with~\eqref{eq:timedelay-finite-shock} upon
substituting the Born-Infeld coefficients
\eqref{eq:bi-wilson-coefficients}.

\section{Constraints from Self-Duality}
\label{SelfDualitySection}

In this section we ask how self-duality constrains the
structure of the bottom-up EFT expansion
\eqref{eq:setup-bottom-up}. In particular, we impose
continuous electric-magnetic duality on the classical
source-free equations of motion and the Bianchi identity.
Our interest in self-dual theories is motivated in part by
string theory, where continuous electric-magnetic duality
arises naturally in the classical worldvolume theory of a
D3-brane.\footnote{The discrete $SL(2,\mathbb Z)$ duality
of type IIB string theory acts in general on the axion and
dilaton as well. Imposing continuous electric-magnetic
duality on the photon sector at fixed couplings is therefore
an additional assumption~\cite{GibbonsRasheed:AxionDuality}.}
Indeed, Born-Infeld electrodynamics provides a particularly
interesting example of a self-dual theory arising from a
UV completion. We would like to understand to what extent the relations among the higher-derivative couplings of Born-Infeld theory follow from self-duality alone.

\subsection{Continuous self-duality}

With the invariants 
$S$ and $P$ defined in~\eqref{eq:setup-action} and assuming $\beta_1=1$,
the Gaillard--Zumino condition for continuous rotations takes the
form~\cite{Gaillard:1981rj,Gibbons:1995cv} 
\begin{equation}
\label{selfduality}
    P(\mathcal{L}_S^2 - \mathcal{L}_P^2 -1) = 2 S \mathcal{L}_S \mathcal{L}_P,
\end{equation}
where $\mathcal{L}_S = \frac{\partial \mathcal{L}}{\partial S}$ and 
$\mathcal{L}_P = \frac{\partial \mathcal{L}}{\partial P}$.

To see what duality itself requires, we temporarily allow terms odd
in $P$, so that the EFT expansion is of the form\footnote{If we include a term $SP/\kappa^2$, substitution into
\eqref{selfduality} sets its coefficient to zero and gives
$\beta_3=\beta_2$.} 
\begin{equation}
\label{LagSP}
\begin{aligned}
 \mathcal L={}&\beta_1 S+\frac{\beta_2 S^2+\beta_3 P^2}{\kappa^2}\\
 &+\frac{\beta_4 S^3+\beta_5 S^2P+\beta_6 SP^2+\beta_7 P^3}{\kappa^4}\\
 &+\frac{\beta_8 S^4+\beta_9 S^3P+\beta_{10}S^2P^2
            +\beta_{11}SP^3+\beta_{12}P^4}{\kappa^6}\\
 &+\frac{\beta_{13}S^5+\beta_{14}S^4P+\beta_{15}S^3P^2
            +\beta_{16}S^2P^3+\beta_{17}SP^4+\beta_{18}P^5}{\kappa^8}
 +O(\kappa^{-10}).
\end{aligned}
\end{equation}
In the following we take
$\beta_1=1$, hence $b_1=-1/4$.
Solving~\eqref{selfduality} order by order in the weak-field expansion
(see also~\cite{Carrasco:2011jv,Babaei-Aghbolagh:2024hti}) gives the following constraints
in the $\beta_i$ basis,
\begin{center}
\begin{tabular}{@{}ll@{}}
\toprule
Order & Coefficients in the EFT expansion~\eqref{LagSP}\\
\midrule
$F^4$ & $\beta_2$ free,\quad $\beta_3=\beta_2$\\[2pt]
$F^6$ & $\beta_4=\beta_6=2\beta_2^2$,\quad $\beta_5=\beta_7=0$\\[2pt]
$F^8$ & $\begin{aligned}[t]
 &\beta_8\ \text{free},\qquad \beta_9=\beta_{11}=0,\\
 &\beta_{10}=2\beta_8-4\beta_2^3,\qquad
 \beta_{12}=\beta_8-4\beta_2^3
 \end{aligned}$\\[4pt]
$F^{10}$ & $\begin{aligned}[t]
 &\beta_{13}=8\beta_2\beta_8-26\beta_2^4,\qquad
 \beta_{15}=16\beta_2\beta_8-60\beta_2^4,\\
 &\beta_{17}=8\beta_2\beta_8-34\beta_2^4,\qquad
 \beta_{14}=\beta_{16}=\beta_{18}=0
 \end{aligned}$\\[4pt]
$F^{12}$ & $\begin{aligned}[t]
 &\beta_{19}\ \text{free},\qquad\beta_{20}=\beta_{22}=\beta_{24}=0,\\
 &\beta_{21}=3\beta_{19}+144\beta_2^5-40\beta_2^2\beta_8,\\
 &\beta_{23}=3\beta_{19}+304\beta_2^5-80\beta_2^2\beta_8,\\
 &\beta_{25}=\beta_{19}+160\beta_2^5-40\beta_2^2\beta_8
 \end{aligned}$\\
\bottomrule
\end{tabular}
\end{center}
where at order
$F^{12}$ we have denoted the coefficients of the term $S^{6-j}P^j/\kappa^{10}$ in the action by
$\beta_{19+j}$, with $j=0,\ldots,6$.
The terms that 
don't appear in the 
perturbative expansion of the BI action \eqref{BIexpansion} have vanishing coefficients, as expected.

We can also write these constraints in the slightly different notation of the expansion in~\eqref{eq:eft-lagrangian}. 
The mapping between the $\beta_i$ basis we are using here and the $b_i$ basis of~\eqref{eq:eft-lagrangian} is
\begin{equation}
    \begin{gathered}
         \beta_1=-4b_1,\qquad (\beta_2,\beta_3)=16(b_2,b_3),\\
 (\beta_4,\beta_6)=-64(b_4,b_5),\qquad
 (\beta_8,\beta_{10},\beta_{12})=256(b_6,b_7,b_8), \; \ldots \; .
    \end{gathered}
\end{equation}
For canonical Maxwell normalization the constraints are then
\begin{center}
\begin{tabular}{@{}ll@{}}
\toprule
Order & Coefficients in \eqref{eq:eft-lagrangian} \\
\midrule
$F^2$ & $b_1=-1/4$ \\
$F^4$ & $b_2$ free, \quad $b_3=b_2$ \\
$F^6$ & $b_4=b_5=-8b_2^2$ \\
$F^8$ & $b_6$ free, \quad $b_7=2b_6-64b_2^3$,\quad $b_8=b_6-64b_2^3$ \\
\bottomrule
\end{tabular}
\end{center}
where we have only included the first few orders.

Examining the self-duality constraints on the coefficients, we can make a few comments.
The non-zero coefficients  of the six-derivative terms, $\beta_4$ and $\beta_6$ (respectively $b_4$ and $b_5$ in the $b_i$ basis), are fixed in terms of the coefficient $\beta_2$ (or $b_2$) controlling the four-derivative terms, $\beta_4 = \beta_6 =  2 \, \beta_2^2$. Thus, their sign is also fixed, independently 
of causality (which requires $\beta_2 \geq 0$). Indeed, $\beta_4$ and $\beta_6$ must be non-negative, or in terms of the $b_i$ basis,
\begin{equation}
    b_4 = b_5 \leq 0 \, .
\end{equation}
The table illustrates a general feature of the self-duality
constraints. Once the four-derivative coupling is specified, no new
parameter enters until order $F^8$. Fixing this second parameter (which we have taken to be $\beta_8$, or $b_6$, depending on the choice of basis) 
determines the remaining eight-derivative couplings as well as all
the ten-derivative ones.
 Similarly, the coefficients of the twelve-derivative terms are fixed except for one, which we have taken to be $\beta_{19}$. 
More precisely, the coefficients of the terms with $2n$ derivatives will be completely fixed when $n=1,3,5,...$ while for 
$n=2,4,6,...$, a single new free parameter enters at each order (as
verified explicitly to high order in~\cite{Babaei-Aghbolagh:2024hti}).

Writing $F^2=F_{\mu\nu}F^{\mu\nu}$ and
$F\widetilde F=F_{\mu\nu}\widetilde F^{\mu\nu}$ and using the self-duality conditions, the 
expansion in the notation of~\eqref{eq:eft-lagrangian} (up to eight derivatives) is
\begin{equation}
\begin{aligned}
 \mathcal L={}&-\frac14 F^2
 +\frac{b_2}{\kappa^2}
     \big[(F^2)^2+(F\widetilde F)^2\big]\\
 &-\frac{8b_2^2}{\kappa^4}
     \big[(F^2)^3+F^2(F\widetilde F)^2\big]\\
 &+\frac{1}{\kappa^6}\Big[
      b_6(F^2)^4+(2b_6-64b_2^3)(F^2)^2(F\widetilde F)^2\\
 &\hspace{89pt}+(b_6-64b_2^3)(F\widetilde F)^4\Big]
 +O(\kappa^{-8}).
\end{aligned}
\label{lagSDsec}
\end{equation}
Both six-field coefficients are non-positive \emph{by self-duality alone}
and are strictly negative for $b_2\ne 0$. 
It is particularly useful to be able to make this point without 
the need to resort to causality, which is not helpful in this context, since the $\sim (F^2)^3$ terms are suppressed compared to  $\sim (F^2)^2$  to keep the EFT expansion valid.
The additional leading-delay
condition~\eqref{eq:eft-leading-bounds} requires $b_2\ge 0$.
As a check, setting $\kappa=b$ and choosing
$(b_2,b_6)=(1/32,5/2048)$ reproduces all the Born-Infeld
coefficients in~\eqref{eq:bi-wilson-coefficients} through order $F^8$.

As we have just seen, self-duality fixes the six-derivative couplings but leaves
an infinite family of free parameters as we go to higher orders. To see how these
remaining couplings affect photon propagation and what additional condition
singles out Born-Infeld theory, it is useful to relate the two optical functions
$W_1$ and $W_2$ on a purely electric background. Writing
$A(S)=\mathcal L_S(S,0)$ and differentiating~\eqref{selfduality} with respect to
$P$ at $P=0$, we find $2S A\,\mathcal L_{PP}(S,0)=A^2-1$ (see also~\cite{BeltranJimenez:2022hvs}). It follows
from~\eqref{eq:setup-characteristics} and Gauss' law that
\begin{equation}
\label{eq:sd-optical-functions}
 1+W_1=A^2\, ,\qquad
 W_2=\frac{d\log A^2}{d\log S}\, ,
 \qquad
 U\equiv\frac{q^2}{2\kappa^2r^4}
 =\frac{S A^2}{\kappa^2}\, .
\end{equation}
Using $S=\kappa^2 U/(1+W_1)$, we can express $W_2$ entirely in terms of $W_1$,
\begin{equation}
\label{eq:sd-optical-relation}
 W_2=\frac{U\,dW_1/dU}{1+W_1-U\,dW_1/dU}\, .
\end{equation}
In a weak-field expansion, if $W_1=aU+cU^n+O(U^{n+1})$ with $n>1$, the
denominator first differs from unity at order $U^n$, giving
$W_2=aU+ncU^n+O(U^{n+1})$. Any nonlinear correction to $W_1(U)$ therefore splits
the two polarizations.

If we further require the absence of birefringence on purely electric
backgrounds (i.e. $W_1=W_2$) for all sufficiently weak fields, then all higher powers
of $U$ must vanish (equivalently, $U\,dW_1/dU=W_1$), leaving
$W_1=W_2=4\beta_2 U$. It follows that $A(S)=(1-4\beta_2 S/\kappa^2)^{-1/2}$,
which reproduces the purely electric Lagrangian $\mathcal L(S,0)$ of Born-Infeld
theory for $\beta_2>0$ (with $b^2=\kappa^2/(2\beta_2)$) and of Maxwell theory
for $\beta_2=0$. Although this directly constrains only the $P=0$ sector, an
analytic self-dual theory is uniquely determined by $\mathcal L(S,0)$
alone~\cite{Gibbons:1995cv,Russo:2024llm}: all free parameters
can be chosen as the coefficients of the even powers of $S$, which are already
fixed by $\mathcal L(S,0)$.\footnote{To see this to all orders, let
$\mathcal L_n$ denote the terms of degree $n$ in $(S,P)$. They first
enter~\eqref{selfduality} through $2(P\partial_S-S\partial_P)\mathcal L_n$, so
once the lower orders are known $\mathcal L_n$ is fixed up to a multiple of
$(S^2+P^2)^{n/2}$. This is a polynomial only for even $n$, and it does not
vanish at $P=0$.} Within the class of analytic self-dual theories, requiring no
birefringence on purely electric backgrounds therefore uniquely selects
Born-Infeld theory for $\beta_2>0$ and Maxwell theory for $\beta_2=0$.


\subsection{Discrete self-duality}
\label{sec:discrete-duality}

So far we have imposed continuous electric-magnetic duality~\eqref{selfduality},
i.e.\ invariance under duality rotations by an arbitrary angle. A weaker
condition is \emph{discrete} self-duality, also known as Legendre
self-duality~\cite{Gibbons:1995cv,Ivanov:2003uj,Russo:2024kto}, which only
requires invariance under a rotation by $\pi/2$. This exchanges, up to a sign,
the equation of motion with the Bianchi identity. 
In terms of the invariants $S$ and $P$, and
for $\beta_1=1$, it reads
\begin{equation}
\begin{gathered}
 \mathcal L(S_D,P_D)=\mathcal L-2S\mathcal L_S-2P\mathcal L_P\, ,\\[2pt]
 S_D=-S(\mathcal L_S^2-\mathcal L_P^2)-2P\mathcal L_S\mathcal L_P\, ,\qquad
 P_D=-P(\mathcal L_S^2-\mathcal L_P^2)+2S\mathcal L_S\mathcal L_P\, ,
\end{gathered}
\label{eq:discrete-condition}
\end{equation}
where the right-hand side of the first line is evaluated at $(S,P)$. Solving this
condition order by order for the parity-invariant\footnote{Unlike continuous self-duality, this discrete symmetry alone does not
forbid parity-odd terms such as $SP$. If such a term is present, the sign of
$b_4$ is no longer fixed.}
expansion~\eqref{eq:setup-bottom-up}, we find that
the four-derivative couplings
remain free, 
while the six-derivative ones are fixed~\cite{Gibbons:1995cv}, and
no constraint arises at eight-derivative order:
\begin{center}
\begin{tabular}{@{}lll@{}}
\toprule
Order & Coefficients in~\eqref{eq:setup-bottom-up} ($\beta_i$ basis) & Coefficients in~\eqref{eq:eft-lagrangian} ($b_i$ basis) \\
\midrule
$F^2$ & $\beta_1=1$ & $b_1=-1/4$ \\
$F^4$ & $\beta_2,\ \beta_3$ free & $b_2,\ b_3$ free \\
$F^6$ & $\beta_4=2\beta_2^2,\quad \beta_6=2\beta_3(2\beta_2-\beta_3)$ & $b_4=-8b_2^2,\quad b_5=8b_3(b_3-2b_2)$ \\
$F^8$ & $\beta_8,\ \beta_{10},\ \beta_{12}$ free & $b_6,\ b_7,\ b_8$ free \\
\bottomrule
\end{tabular}
\end{center}

Compared with continuous self-duality, three main differences emerge.
First, $b_2$ and $b_3$ need no longer be equal, so discrete self-dual theories
can exhibit vacuum birefringence already at leading order.
Second, all three eight-derivative couplings are now free, while continuous
self-duality leaves only one.
Third, while the sign of $b_4$ remains fixed ($b_4\leq0$, independently of the
sign of $b_2$), the sign of $b_5$ is left open.
Completing the square nevertheless yields a relative inequality valid for either sign of $b_2$ and $b_3$,
\begin{equation}
 b_4\leq 0\, , \qquad b_5-b_4=8(b_3-b_2)^2\geq 0\, ,
 \label{eq:discrete-bound}
\end{equation}
or equivalently $\beta_4\geq 0$ and $\beta_6\leq\beta_4$.
The bound 
$b_5\geq b_4$
is saturated if and only if $b_3=b_2$, in which case we recover all continuous self-duality relations through six-derivative order.

Finally, substituting these constraints into the optical coefficients~\eqref{eq:eft-optical-coefficients} gives
\begin{equation}
 w_{2,2}=0\, , \qquad w_{1,2}=512\,b_3(b_3-b_2)\,q^4\, .
 \label{eq:discrete-optics}
\end{equation}
Thus, on a purely electric background, the order-$\kappa^{-4}$ cancellation between the background-field correction and the Coulomb optical response persists for mode 2 irrespective of $b_2$ and $b_3$.
For the other polarization (mode 1)
the cancellation occurs only if $b_3=b_2$ or $b_3=0$. 
Interestingly, even though the cancellation generically fails for mode 1, discrete
self-duality remains predictive. The leading time delays of the two
polarizations determine $b_3$ and $b_2$, respectively, and these in turn fix
$b_4$ and $b_5$. The first subleading corrections to both time delays are
therefore completely determined by the leading ones.

\section{Main Results and Discussion}
\label{sec:result-discussions}

In this section we summarize the main results of our analysis
and discuss some of their physical implications.
One of the questions we are interested in is how much information
about the nonlinear interactions of the electromagnetic field
can be extracted from the scattering observables computed
in Sections~\ref{sec:time-delay} and  \ref{SelfDualitySection}.
While several
of our results, particularly in the case of Born-Infeld theory,
are already known in the literature, the application of our
formalism to the EFT expansion~\eqref{eq:eft-lagrangian}
allows us to identify new relations between the scattering
observables and the Wilson coefficients of the theory.

In particular, we examine the extent to which local causality
constrains the signs of the time delay, the deflection angle
and the radial transit delay, and show how suitable combinations
of these observables can be used to isolate the six-derivative
couplings. We also explore the implications of self-duality
for the EFT expansion, revisiting the cancellation encountered
in Born-Infeld theory and its connection to the absence of
birefringence. Finally, we discuss the helicity-flip probability
of a circularly polarized probe and its sensitivity to departures
from Born-Infeld theory.

\subsection{Summary of results}

We begin by collecting our results for the time delay
$\Delta t_i=\mathcal D_i$, the deflection angle $\Theta_i$
and the radial transit delay $\tau_i$, working in the rest
frame of the source.
As discussed in Section~\ref{sec:general-time-delay},
all three quantities can be extracted from the scattering phase
$\delta_i=\Omega\mathcal D_i(\bimp)$. In particular, from
the time delay $\Delta t_i$ as a function of the
incident impact parameter $\bimp$, one can find both the deflection
angle $\Theta_i=-d\Delta t_i/d\bimp$ and the radial transit delay
$\tau_i=\Delta t_i+\bimp\Theta_i$.
As we saw in Section \ref{sec:time-delay}, 
it's convenient to express these three quantities in terms of the radial coordinate
\begin{equation}
s=\sqrt{C_i(r)}=r\sqrt{1+W_i(r)} \, ,
\end{equation}
which ensures that the turning point is always located at
$s=\bimp$, independently of the interactions\footnote{We assume
that $C_i'(r)>0$ for $r\geq r_{*,i}$, so that we can invert
this relation along the trajectory.}. Changing variables to $s(r)$
in~\eqref{eq:delay-integral}, \eqref{eq:deflection-angle}
and~\eqref{eq:radial-time-delay}, one finds\footnote{Since $s(R)-R\to0$ as $R\to\infty$, the change
of variables leaves the Maxwell subtraction at infinity unchanged.}
\begin{equation}
 \begin{aligned}
 \Delta t_i
 &=2\int_{\bimp}^{\infty}ds\,
   \left(\frac{dr}{ds}-1\right)\sqrt{1-\frac{\bimp^2}{s^2}}\, ,\\[3pt]
 \Theta_i
 &=2\bimp\int_{\bimp}^{\infty}ds\,
   \frac{dr/ds-1}{s^2\sqrt{1-\bimp^2/s^2}}\, ,\\[3pt]
 \tau_i
 &=2\int_{\bimp}^{\infty}ds\,
   \frac{dr/ds-1}{\sqrt{1-\bimp^2/s^2}}\, ,
 \end{aligned}
 \label{eq:general-positive-delays}
\end{equation}
where we have suppressed the polarization index on the inverse
function $r(s)$. 
Notice that 
all three integrands in \eqref{eq:general-positive-delays} contain the same factor $dr/ds-1$, encoding the contributions from the nonlinear interactions. This
observation will be useful when we discuss their signs.

Working with the bottom-up EFT expansion~\eqref{eq:eft-lagrangian}, we have calculated the
perturbative weak-field time delays at fixed charge and finite boost,
in both the source frame~\eqref{eq:eft-phase-delays} and the
laboratory frame~\eqref{finaltimedelays}. Using the dimensionless
expansion parameter 
\begin{equation}
\chi=\frac{q^2}{\kappa^2\bimp^4}\ll1 \, ,
\end{equation}
the time delays in both frames can be written
compactly as
\begin{equation}
 \frac{\Delta t_i}{\bimp}
 =\frac{\Delta v_i}{\Lambda_\beta\bimp}
 =\sum_{n=1}^{N}
 d_{i n}\,\chi^n \, ,
 \qquad i=1,2\, ,
 \label{compacttime}
\end{equation}
where $N$ denotes the order at which one truncates the weak-field
expansion (in our calculation we have retained interactions
through order $F^8$ in the action, corresponding to $N=3$).
The coefficients $d_{i n}$
for the two polarizations, shown here up to $\mathcal{O}(\kappa^{-6})$, are 
\begin{equation}
 \begin{aligned}
 d_{11}&=-\frac{3\pi b_3}{2b_1}\, ,&
 d_{21}&=-\frac{3\pi b_2}{2b_1}\, ,\\[3pt]
 d_{12}&=\frac{35\pi(b_1b_5-6b_2b_3+9b_3^2)}{16b_1^2}\, ,&
 d_{22}&=\frac{35\pi(3b_1b_4-b_2^2)}{16b_1^2}\, ,\\[3pt]
 d_{13}&=-\frac{231\pi\mathcal Q_1}{64b_1^3}\, ,&
 d_{23}&=-\frac{693\pi(2b_1^2b_6+5b_1b_2b_4-6b_2^3)}{64b_1^3}\, ,  \quad \ldots 
 \end{aligned}
 \label{eq:results-coefficients}
\end{equation}
with $\mathcal Q_1$ as in~\eqref{eq:eft-cubic-polynomial}.
We have kept $b_1<0$ arbitrary, with $b_1=-1/4$ for canonical
Maxwell normalization.

As we saw in 
\eqref{eq:eft-six-field-split}, the
coefficients $d_{i2}$ receive contributions from three
distinct effects: the order-$\kappa^{-4}$ terms in the optical
functions evaluated on the Maxwell background, the trajectory
of the probe and the associated shift in its turning point,
and the nonlinear correction to the electric field of the
source entering the leading-order optical functions.
Interestingly, in Born-Infeld theory the first and third
contributions cancel exactly, 
so that the entire correction to the time delay at this order is determined
by the trajectory of the probe in the leading-order optical geometry.
As we will discuss below,
this cancellation extends to a much broader class of
theories satisfying electric-magnetic self-duality.

At fixed charge and couplings, the term of order $\chi^n$ in
$\Delta t_i/\bimp$ gives a contribution to $\Delta t_i$ proportional
to $\bimp^{1-4n}$. 
Using $\Theta_i=-d\Delta t_i/d\bimp$ and 
$\tau_i=\Delta t_i+\bimp\Theta_i$ then gives
\begin{eqnarray}
    \Theta_i&=&\sum_{n=1}^{N}(4n-1)d_{in}\chi^n\, , \nonumber \\
    \frac{\tau_i}{\bimp}&=&\sum_{n=1}^{N} 4n\,d_{in}\chi^n\, .
 \label{eq:results-weights}
\end{eqnarray}
Thus, \emph{the same combinations} of Wilson coefficients -- packaged in $d_{in}$ -- enter all
three observables, with different weights at each order.
We stress that the relative weights $(4n-1)$ and $(4n)$ in the two equations above are general results valid at every perturbative order.
Moreover, the leading contributions, corresponding to the $n=1$, $\mathcal{O}(\kappa^{-2})$ terms in the expressions above, satisfy 
\begin{equation}
\label{eq:observables-relation-general}
\bimp\Theta^{\text{leading}}_i=3\Delta t_i^{\text{leading}} 
 \qquad \text{and} \qquad \tau_i^{\text{leading}}=4\Delta t_i^{\text{leading}} \, .
\end{equation}
As we will see below, deviations from these relations will allow us
to isolate the contributions of the higher-order interactions.

As is well-known, for Born-Infeld theory the two polarizations propagate on the
same optical metric, so that all three observables coincide for
the two modes even beyond the weak-field regime. Expanding the
exact BI time delay result at large impact parameter, we recover
\eqref{compacttime} and~\eqref{eq:results-weights} with $\kappa=b$,
$\chi=\zeta$ and
$(d_{i1},d_{i2},d_{i3})=
(\tfrac{3\pi}{16},\tfrac{175\pi}{1024},\tfrac{4851\pi}{16384})$,
in agreement with the substitution of~\eqref{eq:bi-wilson-coefficients}
into~\eqref{eq:results-coefficients}.

So far in this subsection, we have reviewed the results at fixed charge $q$, for which every term in the laboratory time delay $\Delta v_i$ carries the same boost factor $\Lambda_\beta$, as shown in \eqref{compacttime}.
In this case, 
$\Delta v_i$ diverges in the ultrarelativistic limit $\beta\to1$, 
while $\Delta v_i/\Lambda_\beta$ remains finite and equal to the source frame time delay.
On the other hand, in the scaling limit discussed in Section~\ref{sec:setup-finite-shock}, which holds
$\gamma q^2=4q_0^2$ fixed, the
term of order $\chi^n$ contributes to $\Delta v_i$ as
$\gamma^{1-n}$. Thus, as $\beta\to1$ only the leading term in the series survives, giving 
\begin{equation}
 \begin{aligned}
 \text{scaling limit:} \quad 
 \lim_{\beta\to1}
 \bigl(\Delta v_{1},\Delta v_{2}\bigr)
 =-\frac{12\pi q_0^2}{b_1\kappa^2\bimp^3}
       (b_3,b_2).
 \end{aligned}
 \label{eq:timedelayscalinglimit}
\end{equation}
Requiring this shift to be non-negative 
gives the 
well-known
causality bounds $b_2,b_3\geq0$. 
However, it doesn't allow us to probe the structure of  generic higher derivative contributions to the time delays or deflection angle. This is remedied by working at fixed charge, which 
reveals a much richer structure beyond that visible from the leading weak-field limit.

While positivity of the leading time delays constrains the
signs of the four-derivative couplings, we can learn more
about the structure of the EFT expansion by imposing
self-duality. Indeed, as we saw in
Section~\ref{SelfDualitySection}, in canonical Maxwell
normalization self-duality requires
\begin{equation}
 b_3=b_2\, , \qquad b_4=b_5=-8b_2^2\, .
\end{equation}
Thus, a single independent coupling determines the EFT
expansion through six-derivative order. Interestingly,
self-duality alone leaves the sign of the four-derivative
couplings undetermined, but requires both six-derivative
couplings to be non-positive, independently of any
causality considerations.
More generally, a new independent coupling enters the
analytic self-dual EFT expansion at every order $F^{4n}$,
while the coefficients of the $F^{4n+2}$ interactions are
entirely determined by the lower-order couplings.

An immediate consequence of these constraints is that,
once we match the four-derivative couplings of a self-dual
theory to those of Born-Infeld theory, the six-derivative
couplings automatically agree as well. The first possible
departure from Born-Infeld theory therefore arises at
eight-derivative order, where self-duality leaves an
additional coupling $b_6$ undetermined. As we will see
below, deviations from the Born-Infeld value
$b_6=80b_2^3$ also give rise to a splitting between the
time delays of the two polarizations at this order.

If instead we impose only discrete self-duality, $b_2$ and $b_3$
are independent, but together they still determine both
six-derivative couplings. While $b_4$ remains non-positive,
the sign of $b_5$ is no longer fixed
(see Section~\ref{sec:discrete-duality}).

\subsection{Physical implications and constraints}
\label{sec:results-implications}

We now turn to some of the more interesting features that
emerge from our analysis. We begin with a few general
observations that hold independently of the weak-field
expansion, before examining the implications of our results
for the bottom-up theory.

\medskip
\subsubsection{Local causality and the signs of the observables}
As we saw above, at leading order in the weak-field
expansion the time delay, the deflection angle and the
radial transit delay all have the same sign. It is natural
to ask to what extent this
property holds beyond leading order.
To address this
question, we return to the general relations derived in
Section~\ref{sec:general-time-delay}, which hold independently
of the weak-field expansion.

Recall that the direction in which the probe bends is determined
by how the time delay varies with the impact parameter. A similar
statement holds for the sign of the radial transit delay, since
\begin{equation}
 \Theta_i=-\frac{d\Delta t_i}{d\bimp}\, ,\qquad
 \tau_i=\Delta t_i+\bimp\Theta_i
       =-\bimp^2\frac{d}{d\bimp}
          \left(\frac{\Delta t_i}{\bimp}\right).
 \label{eq:results-signs}
\end{equation}
Using the fact that $\Delta t_i$ vanishes at large impact
parameter, we can integrate these relations to obtain
\begin{equation}
 \Delta t_i(\bimp)=\int_{\bimp}^{\infty}\Theta_i(\bimp^\prime)\,d\bimp^\prime\, ,\qquad
 \frac{\Delta t_i(\bimp)}{\bimp}
 =\int_{\bimp}^{\infty}\frac{\tau_i(\bimp^\prime)}{(\bimp^\prime)^2}\,d\bimp^\prime\, .
 \label{eq:results-integrated-relations}
\end{equation}
Thus, if the probe is always deflected towards the source,
both time delays are non-negative, with $\tau_i\geq\Delta t_i$.
Similarly, a non-negative radial transit delay for all impact
parameters guarantees that $\Delta t_i\geq0$. We therefore have
\begin{equation}
    \begin{aligned}
         \Theta_i\geq0
 \quad\Longrightarrow\quad
 \tau_i\geq0
 \quad\Longrightarrow\quad
 \Delta t_i\geq0\, ,
    \end{aligned}
\end{equation}
where each inequality is understood to hold over the entire
scattering branch connected to large impact parameters.

Notice, however, that a positive time delay constrains only the
\emph{integrated} deflection angle. The probe can therefore bend
away from the source over a range of impact parameters, provided
the inward deflection at larger impact parameters compensates
for it.

It is interesting to ask how these observations relate to local causality.
On the purely electric backgrounds considered here, 
requiring that the probe propagates at or below the speed of
light in every direction and at each point in the electric background 
amounts to imposing $W_i(r)\geq0$~\cite{Schellstede:2016}.
This is precisely the notion of local causality.
To see what this implies for the time delay, we integrate the first line of ~\eqref{eq:general-positive-delays} by parts,
\begin{equation}
 \Delta t_i(\bimp)
 =2\bimp^2\int_{\bimp}^{\infty}ds\,
 \frac{s-r(s)}{s^3\sqrt{1-\bimp^2/s^2}}\, .
 \label{eq:results-abel-delay}
\end{equation}
The boundary terms vanish since the radial momentum vanishes
at the turning point and $s-r(s)\to0$ at infinity. Since
$s=r\sqrt{1+W_i}$, local causality implies $s-r(s)\geq0$
and hence $\Delta t_i\geq0$.
This can also be seen directly from~\eqref{eq:delay-integral}. When
$W_i\geq0$ the probe turns closer to the source, $r_{*,i}\leq\bimp$, and its
radial momentum is nowhere smaller than in Maxwell theory for $r\geq\bimp$.
Both effects increase the time delay.
Local causality alone, however, does not fix the signs of
$\Theta_i$ and $\tau_i$ \footnote{For an explicit example, consider an optical geometry in which
$s-r(s)$ is positive in a shell $s_1<s<s_2$ and vanishes
elsewhere. One can show that for
$\bimp<s_1$ one has $\Theta_i<0$ and $\tau_i<0$ even though $\Delta t_i>0$.
}.

To guarantee that \emph{all three} observables in
\eqref{eq:general-positive-delays} are simultaneously non-negative,
it is sufficient that $dr/ds\geq1$ along the entire outer branch:
\begin{equation}
 \frac{dr}{ds}
 =\frac{\sqrt{1+W_i(r)}}{1+W_i(r)+\tfrac{r}{2}W_i'(r)}
 \geq1 \qquad (r\geq r_{*,i})\, .
 \label{eq:optical-positivity-conditionv2}
\end{equation}
Equivalently, $s-r(s)$ must decrease or remain
constant as we move away from the source. 
Since $s(r)-r\to0$ at infinity,
this condition also ensures that 
$W_i\geq0$.
A particularly simple way of satisfying 
\eqref{eq:optical-positivity-conditionv2} is to have $W_i\geq0$
and $r^2W_i(r)$ non-increasing with $r$.
Indeed, since we assume $C_i'(r)>0$ along the trajectory, the denominator of \eqref{eq:optical-positivity-conditionv2} is then at most one, and the numerator is at least one.
This is precisely
the case in Born-Infeld theory, where
$r^2W_{\mathrm{BI}}=r_{\mathrm{BI}}^4/r^2$ 
and one has $\Delta t_{\mathrm{BI}}>0$, 
$\Theta_{\mathrm{BI}}>0$ and
$\tau_{\mathrm{BI}}>0$
for all scattering trajectories.

\medskip
\subsubsection{Isolating the six-derivative interactions}
We now return to the weak-field expansion of the
bottom-up theory.
As we saw in Section~\ref{sec:bottom-up-time-delay},
when the leading term in~\eqref{compacttime} is positive, a
negative correction at 
$\mathcal{O}(\kappa^{-4})$ can reduce the time
delay without giving rise to a time advance. Thus, the sign of
this correction alone yields no independent bound on 
couplings $b_4$ or $b_5$, as expected from a consistent EFT expansion.

We can, nonetheless, isolate the contribution of the 
six-derivative interactions.
Recall that the leading time delay
falls off as $\bimp^{-3}$, while the first subleading correction falls off as
$\bimp^{-7}$. The combination $\bimp\Theta_i-3\Delta t_i$ therefore
eliminates the leading term.
Indeed, from~\eqref{compacttime} and~\eqref{eq:results-weights}
we construct
\begin{equation}
 \begin{aligned}
 \bimp\Theta_i-3\Delta t_i
      =\tau_i-4\Delta t_i
      =4 \bimp\left[d_{i2}\chi^2+2d_{i3}\chi^3+\mathcal{O}(\chi^4)\right]\, ,
 \end{aligned}
 \label{eq:results-residual}
\end{equation}
which isolates 
$d_{i2}$ to leading order.

As is clear from~\eqref{eq:results-coefficients}, $d_{12}$ and
$d_{22}$ also contain terms quadratic in the four-derivative
couplings. However, the leading delays already determine
$b_3/b_1$ and $b_2/b_1$. Once these ratios are known, the only
remaining unknowns in $d_{12}$ and $d_{22}$ are $b_5/b_1$ and
$b_4/b_1$, respectively. 
Thus, the combination in~\eqref{eq:results-residual} allows us
to extract the two six-derivative couplings separately once the Maxwell normalization $b_1$ is fixed.
However, since this combination is not itself the time delay of a signal,
there is no reason for it to be positive.

\medskip
\subsubsection{The Born-Infeld cancellation and self-duality}
We return to the cancellation we encountered in Born-Infeld
theory in~\eqref{eq:bi-quadratic-split}, and ask how general it is and to what extent it follows from self-duality.
It is useful to express the coefficient $d_{i2}$ of the first
subleading correction to the time delay in terms of the optical
coefficients introduced in~\eqref{eq:eft-optical-coefficients},
\begin{equation}
 d_{i2}
 =\frac{35\pi}{1024\,q^4}\bigl(4w_{i,2}+5w_{i,1}^2\bigr)\, .
 \label{eq:results-d2-split}
\end{equation}
The term proportional to $w_{i,1}^2$ accounts for the trajectory
of the probe, including the shift in its turning point.
The remaining two contributions in~\eqref{eq:eft-six-field-split}
combine into $w_{i,2}$. They arise from evaluating the $\mathcal{O}(\kappa^{-4})$ terms in $W_i$ on the Maxwell background
and from inserting the first correction to the electric field
into the leading term in $W_i$.

There is a simple way to see why these two contributions
cancel in Born-Infeld theory. Recall that, in canonical
Maxwell normalization, Gauss' law fixes the electric
displacement $D(r)=\bar{\mathcal L}_S E(r)=q/r^2$,
independently of the nonlinear interactions. The latter 
determine the relation between the electric displacement
and the electric field. In Born-Infeld theory,
$\bar{\mathcal L}_S=(1-E^2/b^2)^{-1/2}$, and hence
\begin{equation}
 W_1(r)=W_2(r)
 =\frac{E^2}{b^2-E^2}
 =\frac{D^2(r)}{b^2}
 =\frac{q^2}{b^2 r^4}\, .
 \label{eq:results-bi-displacement}
\end{equation}
Thus, the nonlinear dependence of the optical functions
on $E$ precisely compensates for the nonlinear relation
between $E$ and $D$. As a result, the optical functions
are exactly quadratic in the charge, and the cancellation
persists to all orders in the weak-field expansion.
All higher-order corrections to the time delay are therefore determined by
the trajectory of the probe in the fixed optical geometry given
by~\eqref{eq:results-bi-displacement}.

We now ask under what conditions the same cancellation
occurs in bottom-up theories:
\begin{itemize}
\item \emph{Cancellation at $\mathcal{O}(\kappa^{-4})$.}
For nonzero charge the cancellation occurs for both polarizations
if and only if $w_{1,2}=w_{2,2}=0$. From~\eqref{eq:eft-optical-coefficients}
we then find
\begin{equation}
 b_1b_4=2b_2^2\, ,\qquad b_1b_5=6b_2b_3-4b_3^2\, .
 \label{eq:results-cancellation-conditions}
\end{equation}
These conditions fix both six-derivative couplings and imply
$b_4\leq0$. However, they do not require $b_2=b_3$.
Thus, the cancellation can occur even in theories that
exhibit birefringence at leading order -- with the two polarizations propagating at different speeds -- and are
therefore not self-dual.
\item \emph{The role of self-duality.}
Recall from Section~\ref{SelfDualitySection} that, in
canonical Maxwell normalization,
(continuous) self-duality requires
$b_3=b_2$ and $b_4=b_5=-8b_2^2$, leaving a single
independent coupling through six-derivative order.
These relations automatically satisfy the cancellation
conditions~\eqref{eq:results-cancellation-conditions}.
Thus, the cancellation between the nonlinear correction
to the electric field of the source and the $\mathcal{O}(\kappa^{-4})$
optical correction evaluated on the Maxwell background
is a \emph{general feature of analytic self-dual theories}.
Notice that this cancellation occurs already at the level
of the optical functions, independently of the trajectory
of the probe.

Moreover, since $b_3=b_2$, the leading optical functions
coincide for the two polarizations. Together with the
vanishing of $w_{1,2}$ and $w_{2,2}$, this guarantees
the absence of birefringence through $\mathcal{O}(\kappa^{-4})$.
The optical geometry is therefore uncorrected at this order, and the
remaining contribution to the time delay, entirely from the motion of the probe, is
common to both polarizations,
\begin{equation}
 d_{12}=d_{22}=175\pi b_2^2
 =\frac{175}{36\pi}\,d_{i1}^2\, ,\qquad i=1,2\, .
 \label{eq:results-common-six}
\end{equation}
Thus, in any analytic self-dual theory, knowledge of the
leading time delay suffices to predict the first subleading
correction.
Moreover, from~\eqref{eq:results-weights}, in analytic self-dual theories with
$b_2\geq0$, the leading and first subleading contributions to the time delay,
the deflection angle and the radial transit delay are all non-negative, and
identical for the two polarizations. Self-duality alone no longer guarantees
this at $\mathcal{O}(\kappa^{-6})$, where the independent coupling $b_6$ enters.

 Part of this structure survives if we impose only discrete
self-duality. As we saw in Section~\ref{sec:discrete-duality},
the cancellation persists for mode 2 but generically fails
for mode 1. Nevertheless, the leading time delays still
determine the first subleading corrections,
\begin{equation}
 d_{22}=\frac{175}{36\pi}\,d_{21}^2\, ,\qquad
 d_{12}=\frac{35}{36\pi}\,d_{11}(7d_{11}-2d_{21})\, .
 \label{eq:results-discrete}
\end{equation}
Thus, for mode 2 we recover the same relation
as in~\eqref{eq:results-common-six}, while for mode 1
we need to know the leading delays of both polarizations.
Interestingly, even when both leading delays are positive,
the first subleading correction for mode 1 is negative if
$7d_{11}<2d_{21}$. This is in contrast to continuous
self-duality, which guarantees that the first subleading
correction is non-negative for both polarizations.
However, since $d_{12}$ is itself proportional to $d_{11}$,
tuning the leading delay of mode 1 to be small does not
parametrically enhance the relative size of the negative
correction. Thus, at this order the correction cannot give
rise to a time advance in the weak-field regime.


\item \emph{Beyond six-derivative order and the uniqueness
of Born-Infeld theory.}
At eight-derivative order (continuous) self-duality leaves an additional
coupling $b_6$ undetermined. Using
$U=q^2/(2\kappa^2r^4)$, we obtain from
Section~\ref{SelfDualitySection}
\begin{equation}
 \begin{aligned}
 W_1&=64b_2U+2048(b_6-80b_2^3)U^3+O(U^4)\, ,\\
 W_2&=64b_2U+6144(b_6-80b_2^3)U^3+O(U^4)\, .
 \end{aligned}
 \label{eq:results-sd-optics}
\end{equation}
Notice that the cubic correction to $W_2$ is three times
that to $W_1$. Thus, the same combination of Wilson
coefficients controls both the breakdown of the cancellation
and the onset of birefringence. Requiring either the
cancellation or the absence of birefringence to persist
through this order fixes $b_6=80b_2^3$, precisely its
Born-Infeld value.

Interestingly, this connection extends to all orders.
As follows from~\eqref{eq:sd-optical-relation},
if the first
nonlinear term in $W_1$ is proportional to $U^n$, its
coefficient in $W_2$ is $n$ times as large. The two optical
functions can therefore coincide for all sufficiently weak
electric fields only if all higher-order corrections vanish.
Conversely, if the cancellation persists to all orders,
both optical functions reduce to $W_1=W_2=64b_2U$.

Thus, within the class of analytic self-dual theories,
the absence of birefringence on purely electric backgrounds
is equivalent to the persistence of the cancellation to
all orders. Either requirement uniquely selects Born-Infeld
theory for $b_2>0$ and Maxwell theory for $b_2=0$.
\end{itemize}

It is important to distinguish self-duality from the absence of
birefringence on purely electric backgrounds. In general, neither property
implies the other, nor does either property alone guarantee the all-orders
cancellation~\eqref{eq:results-bi-displacement}.
On the one hand, self-dual
theories with $b_6\neq80b_2^3$ are birefringent. On the other hand, in canonical
Maxwell normalization the absence of birefringence on electric backgrounds
through six-derivative order requires only $b_3=b_2$ and $b_5=3b_4+16b_2^2$,
leaving $b_4$ undetermined, while self-duality also fixes $b_4=-8b_2^2$.
A much stronger requirement is the absence of birefringence on \emph{arbitrary}
electromagnetic backgrounds. Among causal nonlinear theories of electrodynamics
admitting a Maxwell weak-field limit, this is known to single out Born-Infeld
theory~\cite{Boillat:1970gw,Plebanski:1970zz,Russo:2023}. 
Our result shows that this stronger requirement is not needed if the theory is
also self-dual and analytic at weak fields. Although neither self-duality nor
the absence of birefringence on purely electric backgrounds is sufficient on
its own, the two together single out Born-Infeld theory for $b_2>0$.

\medskip
\subsubsection{Helicity flip}
So far we have considered the two linear polarizations separately.
If the incident photon is circularly polarized, 
the two linear components of the incident wave have equal
amplitudes and a relative phase of $\pm\pi/2$. The interaction
with the background changes their relative phase by
$\delta_1-\delta_2$, so that the outgoing wave can contain a
component of the opposite helicity~\cite{Dinu:2013gaa,Macleod:2023asi}.

At fixed impact parameter the two linear polarizations of
Section~\ref{sec:setup-optics} propagate independently.
For elastic scattering we normalize each mode to unit flux and
retain only the leading geometric-optics phases. 
In this basis
the scattering matrix is given by
\begin{equation}
 \mathsf S=\operatorname{diag}\bigl(e^{i\delta_1},e^{i\delta_2}\bigr)\, ,
 \qquad \delta_i=\Omega\Delta t_i=\omega\Delta v_i\, .
 \label{eq:results-elastic-phase}
\end{equation}
Here $\delta_i$ is the full scattering phase of~\eqref{eq:scattering-phase},
including both the incoming and outgoing parts of the trajectory.
We neglect subleading phases
from polarization transport~\cite{Perlick:2018}.

Passing to the circular-polarization (helicity) basis,
$|\pm\rangle=(|1\rangle\pm i|2\rangle)/\sqrt{2}$,
we obtain the helicity-flip amplitude and the corresponding
transition probability,
\begin{equation}
 \begin{aligned}
 \langle-|\mathsf S|+\rangle
 &=\frac{e^{i\delta_1}-e^{i\delta_2}}{2}
 =i\,e^{i(\delta_1+\delta_2)/2}\, \sin\!\left(\frac{\delta_1-\delta_2}{2}\right),\\[3pt]
 P_{+\to-}=P_{-\to+} &=|\mathsf S_{-+}|^2
 =\sin^2\!\left[\frac{\Omega}{2}(\Delta t_1-\Delta t_2)\right]
 =\sin^2\!\left[\frac{\omega}{2}(\Delta v_1-\Delta v_2)\right].
 \end{aligned}
 \label{eq:results-flip}
\end{equation}
Only the difference between the two delays enters
the probability. The same interference mechanism underlies
helicity flip in strong-field QED~\cite{Dinu:2013gaa,Macleod:2023asi}.
In scattering off charged black holes the analogous phase difference
is between the two parity channels~\cite{Crispino:2014eea}.

In applying~\eqref{eq:results-flip} to a wave packet, we have
assumed that the two outgoing components overlap coherently
and have equal amplitudes in the mode being observed. In general
the two polarizations are deflected by different angles and can
reach the detector at different times. In particular,
$\Delta t_1-\Delta t_2$ determines the relative phase at fixed
impact parameter. 
A comparison of arrival times at a given
detector would also have to take into account the two outgoing
trajectories. If the two components become sufficiently separated
in space or time, their interference is suppressed and
\eqref{eq:results-flip} no longer applies.

Using the framework we just described, we can now ask which interactions  can in principle be probed by measuring a change in helicity.
From~\eqref{eq:results-coefficients} we obtain
\begin{equation}
 \begin{aligned}
 \frac{\Delta t_1-\Delta t_2}{\bimp}
 ={}&-\frac{3\pi}{2b_1}(b_3-b_2)\chi
 +\frac{35\pi}{16\, b_1^2}
 [b_1(b_5-3b_4)+(b_2-3b_3)^2]\chi^2\\
 &-\frac{231\pi}{64 \, b_1^3}
 [\mathcal Q_1-3(2b_1^2b_6+5b_1b_2b_4-6b_2^3)]\chi^3
 +O(\chi^4)\, ,
\end{aligned}
 \label{eq:results-bu-splitting}
\end{equation}
where $\mathcal Q_1$ is given in~\eqref{eq:eft-cubic-polynomial}.
The order at which the two delays first differ depends on the
relations among the Wilson coefficients:
\begin{itemize}
 \item \emph{Generic couplings:} 
 The leading difference is proportional to $b_3-b_2$ and starts at the four-derivative order $O(\kappa^{-2})$.
  This is the only combination of non-linear couplings that enters the difference of the laboratory time delays in the scaling limit~\eqref{eq:timedelay-finite-shock}.
\item \emph{Equal four-derivative couplings ($b_3=b_2$):}
The leading $\mathcal{O}(\chi)$ term vanishes, and the
first possible splitting arises at order $\kappa^{-4}$,
\begin{equation}
 \left.\frac{\Delta t_1-\Delta t_2}{\bimp}\right|_{b_3=b_2}
 =\frac{35\pi}{16b_1^2}
   \left[b_1(b_5-3b_4)+4b_2^2\right]\chi^2+O(\chi^3)\, .
 \label{eq:results-six-splitting}
\end{equation}
When $b_3=b_2$ the leading optical functions coincide.
The corrections to the time delays due to the deflection
of the probe and the change in the electric field of the
source are therefore identical for the two polarizations
and drop out of their difference at this order.
The remaining $4b_2^2$ term in~\eqref{eq:results-six-splitting}
comes from expanding the optical functions on the Maxwell
background, as can be seen directly
from~\eqref{eq:eft-six-field-split}.

Thus, at this order the helicity-flip amplitude is sensitive
to a single combination of the six-derivative couplings,
$b_5-3b_4$.

\item 
\emph{Self-dual theories.} For $b_1=-1/4$, self-duality gives
$b_3=b_2$ and $b_4=b_5=-8b_2^2$, so that the bracket
in~\eqref{eq:results-six-splitting} vanishes. Using in addition
$b_7=2b_6-64b_2^3$, we find
\begin{equation}
 \frac{\Delta t_1-\Delta t_2}{\bimp}
 =-\frac{231\pi}{4}(b_6-80b_2^3)\chi^3+O(\chi^4)\, .
\end{equation}
Thus, the first possible splitting measures the combination $b_6 - 80 b_2^3$. Recall that self-duality leaves the eight-derivative coupling
$b_6$ undetermined. For Born-Infeld theory $b_6=80b_2^3$
and the splitting vanishes, as expected from the absence
of birefringence.
\end{itemize}
Notice that the weak-field condition $\chi\ll1$ does not
justify expanding the sine in~\eqref{eq:results-flip}. 
Since
$\Omega\bimp\gg1$, even a small difference in the time delays
can give rise to an appreciable relative phase. In this case
we must retain the full sine and require that the error in the
relative phase due to the omitted terms be small compared with
unity.

If, in addition, $\Omega|\Delta t_1-\Delta t_2|\ll1$,
the helicity-flip probability reduces to
\begin{equation}
 P_{+\to-}\simeq\frac{\Omega^2}{4}
 (\Delta t_1-\Delta t_2)^2\, .
\end{equation}
In particular, for self-dual theories with
$b_6\neq80b_2^3$, we obtain
\begin{equation}
 P_{+\to-}\simeq
 \left[\frac{231\pi}{8}\,\Omega\bimp
 (b_6-80b_2^3)\chi^3\right]^2\, .
\end{equation}
This result holds for $1/(\Omega\bimp)\ll\chi\ll1$, so that the signal is not
masked by the effects we have neglected\footnote{We estimate that corrections to
geometric optics contribute a relative phase of order $\chi/(\Omega\bimp)$, and
operators with derivatives of $F$ one of order $\Omega\chi/(M^2\bimp)$. For
Wilson coefficients of order one and $\Omega\ll M$, both are negligible compared
to the signal, which is of order $\Omega\bimp\chi^3$, provided
$\chi\gg1/(\Omega\bimp)$.}. Since geometric optics 
requires \(\Omega \bimp\gg1\), such a parametric window can always be realized by an appropriate choice of the source charge.

An interesting feature of the helicity-flip probability is
that it allows us to probe subleading Wilson coefficients
in the EFT expansion. Indeed, since the probability depends
only on the difference between the two time delays, any
contribution common to both polarizations drops out.
For $b_3=b_2$, the four-derivative contribution cancels,
and the leading helicity-flip probability becomes sensitive
to the six-derivative couplings through the combination
$b_1(b_5-3b_4)+4b_2^2$. Imposing self-duality eliminates
this contribution as well, allowing us to probe the
eight-derivative coupling $b_6$ through its departure
from the Born-Infeld value $80b_2^3$.
Thus, interactions that are subleading in the individual
time delays can give rise to the leading contribution
to the helicity-flip probability.

In Born-Infeld theory the two optical metrics coincide for all
field strengths on the physical branch. The helicity-flip
probability therefore vanishes for all scattering trajectories
at leading order in geometric optics\footnote{This argument concerns only the leading phases. It does not
address finite-frequency corrections to polarization
transport~\cite{Perlick:2018}.}.
At fixed $b_2>0$, a nonzero leading helicity-flip signal can thus
distinguish a self-dual theory with $b_6\neq80b_2^3$ from
Born-Infeld theory. While the probability alone is insensitive to the
\emph{sign} of $b_6-80b_2^3$, the ordering of the two delays at large
impact parameter fixes it.

Note that a nonzero helicity-flip probability in a self-dual theory
does not conflict with tree-level helicity conservation in
vacuum~\cite{Rosly:2002jt,Novotny:2018iph}. 
In vacuum, continuous electric-magnetic duality rotates the two photon
helicities by opposite phases and therefore conserves net helicity.
Here, by contrast,
the probe scatters off a fixed purely electric source that breaks this
symmetry (a duality rotation would turn it into a dyon), allowing the
background to exchange helicity with the probe.

In summary, measuring the parametric scaling of $P_{+\to-}$
with $\chi$ can potentially  separate 
different EFTs. 
If the first nonzero difference between the two delays occurs
at order $\chi^n$ in $(\Delta t_1-\Delta t_2)/\bimp$, then
$P_{+\to-}/(\Omega\bimp)^2$ scales as $\chi^{2n}$.
The leading power is therefore generically $\chi^2$, increasing
to $\chi^4$ when only $b_3=b_2$ is imposed and to $\chi^6$
in a generic analytic self-dual theory. This scaling tells us
at which order birefringence first affects the delays.

\section{Conclusions and Future Directions}
\label{sec:conclusions}

In this paper we asked what the scattering of light off an electric charge can
teach us about higher-derivative interactions in nonlinear electrodynamics, and
what further restrictions follow from self-duality. Working at leading order in
geometric optics, we computed the time delay, the deflection angle and the
radial transit delay of each photon polarization, both in a bottom-up EFT
through eight-derivative order and in Born-Infeld theory, where one can retain the
full nonlinear dependence on the background field. Keeping the charge of the
source fixed allowed us to access the higher-order interactions, whose
contributions disappear in the usual shockwave limit.

Our first observation is that self-duality is remarkably predictive. In any
analytic self-dual theory, the nonlinear correction to the electric field of the
source cancels against the next-order optical response, so that the leading time
delay completely determines the first subleading correction. The same symmetry
fixes the signs of the six-derivative couplings, which causality of the leading
time delay leaves undetermined. Thus, once the four-photon interaction is
specified, the six-derivative terms of the Born-Infeld expansion are not special
to Born-Infeld theory, but follow from self-duality alone. The first new
information enters at eight-derivative order, through a single coupling.
Requiring the absence of birefringence on electric backgrounds then fixes this
coupling, together with all the higher-order ones, and singles out Born-Infeld
theory when the four-derivative coupling is positive.

We have also shown that interactions
that are subleading in the individual time delays can give the leading
contribution to a suitable combination of observables. Combining the time delay
with the deflection angle isolates the six-derivative couplings, while in
self-dual theories the helicity-flip probability directly probes the departure of
the eight-derivative coupling from its Born-Infeld value.
In addition, we identified sufficient conditions for the time delay to be
non-negative and for the probe to bend towards the source, which hold even for
large deflections. While local causality is enough to ensure the former, the
latter also depends on how the optical response varies with the distance from
the source.

A natural extension of our analysis is to include operators with additional
derivatives acting on the field strength, such as $\partial^2F^4$ and
$\partial^4F^4$. Unlike the $F^6$ and $F^8$ interactions studied here, these
contribute already at quadratic order in the charge of the source, and
at sufficiently high order in derivatives they are expected to make the time delay
depend on the frequency of the probe~\cite{deRham:2020zyh,CarrilloGonzalez:2023}.
It would be
interesting to see how much of our framework carries over to this dispersive
regime, and how the resulting constraints compare with positivity bounds on
$2\to2$ photon scattering~\cite{Henriksson:2021ymi}.

It would also be interesting to include gravity. Time delays have been used to
constrain gravitational EFTs in a variety of
settings~\cite{Camanho:2014apa,Papallo:2015TimeDelay,AccettulliHuber:2020,deRham:2021GravityEFT},
including shockwaves in Einstein-Maxwell theory with higher-derivative
corrections~\cite{Cremonini:2023,Cremonini:2024lxn,Grojean:2025}. 
In this case, operators involving the curvature enter alongside the purely
electromagnetic ones, and the corrections to the metric must be treated on the
same footing as those to the electric field. 
Moreover, in the background electromagnetic field the probe sources a metric
perturbation at linear order, which may also contribute to the time delay once
higher-derivative operators are included~\cite{Grojean:2025}.
The question is then whether the cancellation
between the 
correction to the source field
and the optical response survives once the geometry itself
is corrected, and whether electric-magnetic duality still relates different
orders in the time delay.

Finally, our analysis raises the broader question of which principles constrain
the higher-order couplings of a low-energy EFT. Self-duality fixes some of them,
but leaves others free, starting with a single coupling at eight-derivative
order. In Born-Infeld theory its value is dictated by the UV completion, and it
would be interesting to understand whether more general consistency conditions
restrict it, or at least fix the sign of its departure from the Born-Infeld
value. As for causality, while a non-negative leading time delay gives no
independent bound on the $F^6$ and $F^8$ couplings, stronger constraints may
follow from identifying regimes in which a time advance could be
resolved~\cite{Camanho:2014apa,deRham:2020zyh,Chen:2021bvg,CarrilloGonzalez:2023},
and from combining time delays with dispersive and bootstrap
methods~\cite{Adams:2006,Henriksson:2021ymi,Kruczenski:2022lot}. Overall, our
results suggest that symmetries inherited from the UV theory, together with a
judicious choice of observables, can expose correlations among low-energy
couplings that causality alone leaves undetermined.

\acknowledgments

We are grateful to Muthusamy Rajaguru and George Tringas for early
collaboration on this project. We also thank Brian McPeak and Dmitri Sorokin
for many valuable conversations. This work is supported
in part by the NSF grant PHY-2609419. MM acknowledges the support of the Dr. Hyo Sang Lee Graduate Fellowship from
the College of Arts and Sciences at Lehigh University.  SC would also like to thank the Simons Center for Geometry and Physics, the Centro de Ciencias de Benasque Pedro Pascual
and the Aspen Center for Physics, where some of this work was performed.
\medskip

\noindent \textbf{AI assistance:} The authors used large language models (Claude, ChatGPT and Gemini) 
to improve the presentation of the manuscript,
including suggesting and editing text, and to perform independent checks of some
of the calculations. The authors have reviewed all the content and take full
responsibility for it.

\typeout{TIMEDELAY-BODY-LAST-PAGE: \thepage}

\bibliographystyle{JHEP}
\bibliography{cite}

\end{document}